\documentclass[aps,twocolumn,superscriptaddress,floatfix,preprintnumbers,nofootinbib]{revtex4-1}
\usepackage[utf8]{inputenc}  
\usepackage{amsmath}
\usepackage{amssymb} 
\usepackage{multirow}

\usepackage{enumerate}
\usepackage{amsmath}  
\usepackage{tikz}
\usepackage{tipa}
\usepackage{CJKutf8}
\usepackage{feynmf}
\usepackage{slashed}
\usepackage{braket}
\usepackage[toc,page]{appendix}
\usepackage{url}
\usepackage{natbib}
\usepackage{graphicx}
\usepackage[pdftex,bookmarks,linktocpage,pdfpagelabels,plainpages=false,hyperfigures,linkcolor=blue,citecolor=blue]{hyperref} %
\hypersetup{colorlinks=true}

\usepackage{mathrsfs,amssymb}  
\usepackage{cancel}
\usepackage[normalem]{ulem}
\usepackage{array}
\usepackage{booktabs}
\usepackage{xspace}
\usepackage{verbatim}

\newcommand{\MeVu}{\ensuremath{\text{Me\hspace{-.08em}V}}\xspace}
\newcommand{\GeV}{\ensuremath{\,\text{Ge\hspace{-.08em}V}}\xspace} %
\newcommand{\MeV}{\ensuremath{\,\text{Me\hspace{-.08em}V}}\xspace}

\begin{document}

\author{Hyunyong Kim}
\email{hyunyong.kim@cern.ch}
\affiliation{Department of Physics and Astronomy, Seoul National University, Seoul 08826, Republic of Korea}

\author{Jaehoon Yu}
\email{jaehoon@uta.edu}
\affiliation{Department of Physics, University of Texas, Arlington, TX 76019, USA}

\author{Doojin Kim}
\email{doojin.kim@usd.edu}
\affiliation{Department of Physics, University of South Dakota, Vermillion, SD 57069, USA}

\author{Jong-Chul Park}
\email{jcpark@cnu.ac.kr}
\affiliation{Department of Physics and Institute for Sciences of the Universe, Chungnam National University, Daejeon 34134, Republic of Korea}

\title{DAMSA at an Electron Beam Dump}

\begin{abstract} 
We  investigate the search potential for bosonic mediators such as axion-like particles (ALPs) at very short-baseline beam-dump experiments, focusing on prompt-decay signals of ALPs. Using the DAMSA experiment proposal as a foundation, we highlight its novel approach of placing a compact detector within  a meter of the beam target to achieve high sensitivity to light mediators in the MeV-scale mass range. To address practical challenges such as beam-related neutron backgrounds and pile-up effects due to its close proximity to the beam target, we propose DAMSA in an electron-beam configuration at the 8\GeV electron beam of the Linac to End Station A (a.k.a. LESA) facility at SLAC. Since electron beams produce far fewer hadrons than proton beams, this configuration provides a cleaner  environment for evaluating background mitigation strategies while probing unexplored regions of ALP parameter space, particularly in the diphoton  final state. We detail experimental designs, background analyses, and sensitivity estimates, demonstrating that even a compact and cost-effective setup could significantly advance the exploration of light mediator physics in the prompt-decay regime. Our findings also provide useful guidance for identifying the detector capabilities and potential improvements needed to effectively suppress backgrounds and enhance the sensitivity of future  very short-baseline searches for new physics.
\end{abstract}

\maketitle

\section{Introduction} 

The search for new physics beyond the Standard Model (SM) has increasingly focused on exploring the dark sector, hypothesized to be a hidden sector of particles, and the interactions which are feebly or very weakly coupled to the visible SM particles. 
Dark-sector bosonic mediators, such as axion-like particles (ALPs)~\cite{ParticleDataGroup:2024cfk,Georgi:1981pu,Choi:2009jt,Dias:2014osa} and dark photons~\cite{ParticleDataGroup:2024cfk,Okun:1982xi,Galison:1983pa,Holdom:1985ag,Chun:2010ve}, are particularly compelling candidates. 
These particles could bridge the dark sector and the SM, providing insights into unresolved phenomena such as dark matter, neutrino mass generation, and the strong CP problem. 
Their potential interactions with SM particles make them promising targets for experimental searches in controlled laboratory environments.

In particular, (\MeVu-scale) light mediators are well motivated as they often arise in models of \MeVu-scale thermal dark matter~\cite{Chun:2008by,Batell:2022xau} and as potential solutions to various experimental anomalies including ATOMKI~\cite{Krasznahorkay:2015iga,Krasznahorkay:2019lyl,Krasznahorkay:2021joi,Krasznahorkay:2022pxs,Krasznahorkay:2023sax}, 
LSND~\cite{LSND:2001aii}, and MiniBooNE~\cite{MiniBooNE:2008yuf,MiniBooNE:2018esg,MiniBooNE:2020pnu}. 
Beam-dump type experiments or more generally fixed-target experiments including CHARM~\cite{DIDDENS198027}, E137~\cite{Abashian:1980pb}, E141~\cite{Arnold:1986az}, E774~\cite{Chrien:1987rq}, LSND~\cite{LSND:1996jxj}, $\nu$Cal~\cite{Blumlein:1990ay}, NOMAD~\cite{NOMAD:1997pcg}, NA64~\cite{Andreas:2013lya}, Orsay~\cite{Davier:1989wz}, and U70~\cite{Sissakian:2005tgz} are well-suited for probing such light, feebly interacting bosonic mediators. 
In these setups, an intense beam of particles, such as protons or electrons, impinges on a dense target or dump, leading to the production of these mediators through processes like bremsstrahlung, meson decays, or direct interactions. 
If produced, these mediators may decay into SM particles such as photons, electrons, muons, or hadrons, resulting in detectable signatures, and/or scatter off detector materials (e.g., nuclei, nucleons, and electrons), inducing visible recoils~\cite{Dent:2019ueq}.

A particularly interesting regime for beam-dump experiments involves mediators that decay almost immediately after production in the dump area, i.e., relatively short-lived mediators. 
In this case, the experimental sensitivity relies heavily on the detection of the decay products in close proximity to the target area. 
Such setups are advantageous for constraining the parameter space of light mediators with relatively large couplings and/or masses. 
In contrast, long-baseline experiments may fail to detect these particles because their decay products are absorbed  before they reach the active detection regions.

Several recent proposals involving very short-baseline beam-dump setups are designed to probe this regime. 
A notable example is {\bf DA}rk {\bf M}essenger {\bf S}earch at an {\bf A}ccelerator, or DAMSA, originally proposed using a 600\MeV high-intensity proton beam at the RAON facility in Korea, as described in Ref.~\cite{Jang:2022tsp}. 
The underlying experimental concepts capitalize on achieving high sensitivity to mediator couplings by utilizing a 1-m-scale short decay length. 
Searches for light mediators, such as ALPs, in this setup not only offer complementary constraints to those from collider experiments, astrophysical observations, and cosmological probes, but also enable the exploration of new regions of parameter space that have not been previously probed. 

The idea was further developed into the portable DAMSA framework~\cite{Kim:2024vxg}. 
The authors conducted a systematic study of the beam-dump ``ceiling''~\cite{Kim:2024vxg,Dutta:2023abe}, which represents a sensitivity limit in experiments searching for fast-decaying light mediators. 
They identified key experimental factors influencing the ability to probe beyond this ceiling. 
The findings in Ref.~\cite{Kim:2024vxg} reveal that neither high beam intensity nor large detector volumes are essential.
Building on these insights, the authors proposed cost-effective and compact ``tabletop'' experiments deployable across multiple facilities, such as PIP-II~\cite{Ainsworth:2021ahm} at FNAL, and SPS~\cite{Ahdida:2019ubf} and LHC-dump~\cite{Maestre:2021ajm} at CERN, utilizing their different beam energies. 
Such portable setups are presented as practical and feasible solutions to enhance the exploration of uncharted parameter spaces in the prompt-decay region, substantially advancing light mediator searches and the understanding of new physics.

Despite these promising physics opportunities, the close proximity of the detector to the beam target, which is essential for probing the prompt-decay regime, poses experimental challenges in mitigating beam-related backgrounds and pile-up effects. Before realizing the full physics potential of DAMSA at proton beam facilities, it is therefore worthwhile to investigate these challenges in a relatively clean background environment. To this end, in this paper, we consider a pathfinder experiment utilizing the 8 GeV electron beam at the Linac to End Station A (LESA) facility at SLAC, taking advantage of the substantially lower hadron production compared to proton beam dumps. Taking the diphoton decay of ALPs as a benchmark physics case, we investigate potential backgrounds and strategies for their mitigation, along with the expected sensitivity to ALP signals. Our study is also intended to provide guidance on the detector capabilities and potential design improvements needed for future DAMSA experiments.

The rest of this paper is structured as follows. 
In Sec.~\ref{sec:motivations}, we begin by presenting the challenges in very short-baseline experiments and elaborate on our motivation for a pathfinder experiment at an electron beam-dump facility. 
It will then be followed by a brief review of the main concept behind the DAMSA proposal in Sec.~\ref{sec:precis}, followed by a theoretical description of the ALP models interacting with SM photons used in our case study in Sec.~\ref{sec:model}. 
Experimental design specifications for the 8\GeV electron beam are detailed in Sec.~\ref{sec:experiment}. 
In Sec.~\ref{sec:bg}, we provide an in-depth discussion of our background analyses, covering the beam-induced pile-up environment and the correlated and accidental diphoton backgrounds that could mimic ALP decay signals. 
Beam-related neutrons enter this study through the pile-up environment; a dedicated study of neutron-induced diphoton backgrounds, for which the measurement at LESA itself is intended, is left for future work. 
Based on this study, we establish a set of analysis cuts to effectively suppress backgrounds while retaining signal events.
Our sensitivity estimates for ALP signals, along with related discussions, are presented in Sec.~\ref{sec:result}. 
Finally, the summary of our study is provided in Sec.~\ref{Sec:conclusions}.

\section{Experimental Challenges and the Pathfinder Strategy}\label{sec:motivations}

While the DAMSA proposal~\cite{Yu:2025mlx,DAMSA:2026wp,Bhattarai:2026wxm} allows for great physics opportunities in light mediator searches, a critical challenge lies in mitigating backgrounds induced by beam-related neutrons (BRN) due to the use of high-intensity proton beams. 
The detector's close proximity to the beam target, while beneficial for capturing prompt-decay signals, limits the effectiveness of neutron shielding, including thermal neutrons, thereby increasing the likelihood of producing signal-mimicking events. 
However, if the signal of interest exhibits distinct and identifiable features, such backgrounds can be substantially suppressed by implementing a carefully devised set of selection  criteria to reject BRN-induced accidental events while preserving high signal  acceptance. 
Nonetheless, it remains a crucial task to thoroughly understand the behavior of BRN-initiated backgrounds, particularly given the substantial uncertainties in BRN flux. 
In addition to the challenges posed by BRN, soft particles escaping from the beam target can generate a substantial number of pile-up events, depositing uncontrollable amounts of energy in the detector modules. 
This unintended energy deposition degrades the detector's performance in identifying and capturing signal events, necessitating effective strategies to mitigate this issue.

To address these challenges, in this paper, we propose conducting a pathfinder experiment at electron beam-dump facilities using a DAMSA detector to evaluate and refine strategies for mitigating these practical issues. 
By design, electron beams are expected to produce far fewer hadrons than proton beams when striking a beam target. 
This results in a significantly lower production of BRN. 
Consequently, electron beam-dump facilities provide a cleaner environment to examine BRN-induced backgrounds, understand their behavioral characteristics, and evaluate detector requirements for handling pile-up events effectively. 
To this end, we focus once again on the diphoton final state of ALPs as a benchmark physics case study and propose an experiment using the 8\GeV electron beam of the LESA facility at SLAC~\cite{Markiewicz:2022pgr}, which has also been identified as the first-stage site of the DAMSA program~\cite{DAMSA:2026wp}. 
This experiment not only serves as a stepping stone toward future DAMSA experiments at higher-energy proton beam facilities but also offers a unique opportunity to effectively probe the prompt-decay region of light mediators.
In addition to exploring the physics potential of DAMSA at LESA, our study aims to identify the detector capabilities needed to effectively mitigate beam-induced backgrounds and reconstruct new physics signals. 
In particular, by examining the pile-up environment and signal-like diphoton backgrounds, we seek to provide useful guidance for improving the detector design and developing effective background rejection strategies in future DAMSA experiments.

\section{Precis of DAMSA}\label{sec:precis}

The DAMSA experiment~\cite{Jang:2022tsp} is a novel proposal designed to explore dark-sector particles (e.g., ALPs), using rare nuclear isotope accelerator facilities. 
These facilities, which are characterized by high-intensity but relatively low-energy proton beams, are expected to create an optimal environment for producing dark-sector mediators while minimizing potential backgrounds from secondary charged and neutral particles like neutrino-induced events. 
The experimental setup places a precision detector almost immediately downstream ($\sim 1$~m) of the proton beam dump, allowing efficient detection of prompt-decay signals from dark-sector particles (see also Fig.~1 in Ref.~\cite{Jang:2022tsp}).

The initial DAMSA proposal leverages a combination of high-flux proton beams and proximity of the detector to the particle production source. 
By employing a dense meter-scale tungsten target followed by a neutron moderator, the setup aims to mitigate BRN-induced backgrounds effectively. 
The original physics case study focuses on ALPs that decay into diphoton signals, which can be efficiently identified using a high-resolution electromagnetic calorimeter (ECAL). 
The compact and modular design allows for sensitive searches in (relatively) high-mass, high-coupling parameter space that remains unexplored by other (cosmological and astrophysical) approaches and accelerator-based (including beam-dumps) experiments.

Through detailed simulations, the study shows that DAMSA can achieve remarkable sensitivities to ALPs in a mass range around 100\MeV and coupling strengths between $\sim 10^{-6}$ and $\sim 10^{-4}\GeV^{-1}$, a parameter space not yet constrained by existing experiments. 
The strategic use of the prompt-decay region enhances detection capabilities, especially for short-lived particles. 
This capability stems from the unique configuration of the experiment, including the use of selection criteria like distance of closest approach, timing differences, and invariant-mass matching to significantly suppress formidable BRN-induced backgrounds~\cite{Jang:2022tsp}.

Furthermore, a follow-up study~\cite{Kim:2024vxg} demonstrates that the optimized design specifications for exploring prompt-decay regions enable the feasibility of cost-effective and high-impact experiments that utilize existing or upcoming accelerator facilities. 
This approach not only opens new avenues for dark-matter research but also establishes a precedent for using compact and portable setups to explore uncharted physics in diverse locations~\cite{Kim:2024vxg}. 
By achieving significant results even with short data collection periods, DAMSA highlights a scalable and efficient method to advance our understanding of the dark sector~\cite{Kim:2024vxg}.

\section{Benchmark Physics Case}\label{sec:model}

As a generalization of the QCD axion~\cite{Peccei:1977hh,Wilczek:1977pj,Weinberg:1977ma,Kim:1979if}, ALPs are a class of pseudo-scalar particles predicted in various extensions of the SM.  Depending on their specific interactions, ALPs can be embedded in a wide range of
models including those for heavy axions in the \MeV--\GeV mass range (see, e.g., Refs.~\cite{Jaeckel:2010ni,Alonso-Alvarez:2018irt,Hook:2019qoh,DiLuzio:2020wdo}). A notable feature of ALPs is their interaction with SM photons, which not only facilitates their production and detection in experimental settings but also supports a broad range of applications in astrophysics and cosmology. This simple interaction structure has contributed to significant interest in this class of ALPs~\cite{Zioutas:1998cc,CAST:2017uph,Kahn:2016aff,Salemi:2019xgl,ADMX:2001dbg,ADMX:2018gho,JacksonKimball:2017elr,Brubaker:2016ktl,Droster:2019fur,Spector:2019ooq,Melissinos:2008vn,DeRocco:2018jwe,Liu:2018icu,Obata:2018vvr,Feng:2018pew,Berlin:2018bsc,LDMX:2018cma,Volpe:2019nzt,Berlin:2018pwi,Alekhin:2015byh,Bauer:2018uxu,NOMAD:2000usb,Bonivento:2019sri,Abe:2012ut,EDELWEISS:2018tde,LUX:2017glr,PandaX:2017ock,XENON:2019gfn,SuperCDMS:2019jxx,Davoudiasl:2009fe,Bernabei:2001ny,Armengaud:2013rta,XMASS:2017sij,Jang:2022tsp,Jho:2022wxd}. In this section, we outline the theoretical framework describing ALP-photon interactions, including the relevant Lagrangian, scattering cross sections, and decay properties.

The interaction between ALPs and photons is governed by the following effective Lagrangian:
\begin{equation}
    \mathcal{L}_{\rm int} \supset -\frac{1}{4}g_{a\gamma\gamma}aF_{\mu\nu}\Tilde{F}^{\mu\nu}, \label{eq:lagrangian}
\end{equation}
where $g_{a\gamma\gamma}$ represents the ALP-photon coupling constant, $a$ denotes the ALP field, $F_{\mu\nu}$ is the electromagnetic field strength tensor, and $\Tilde{F}_{\mu\nu}$ is its dual. This term allows for the conversion of photons into ALPs and vice versa, enabling processes such as the Primakoff effect~\cite{Primakoff:1951iae}, where ALPs are produced through photon interactions with atomic nuclei.

The production of ALPs in experimental setups often relies on the Primakoff effect, where photons interact with nuclei to produce ALPs. Within the beam target, an enormous number of photons are produced through the electromagnetic showering process of charged particles. The production cross-section $\sigma_P$, as a function of the angular variables of ALP, is expressed as:
\begin{equation}
    \frac{d\sigma_P}{d\theta'_a }= \frac{1}{4} g_{a\gamma\gamma}^2\alpha Z^2 \left[F(t)\right]^2\frac{p_a^4\sin^3\theta'_a}{t^2}\,, \label{eq:primakoff}
\end{equation}
where $\alpha$, $Z$, and $p_a$ represent the electromagnetic fine structure constant, the atomic number of the target material (tungsten target in this study), and the momentum of the outgoing ALP, respectively. The momentum transfer is given by $t=m_a^2-2E_\gamma(E_a-p_a\cos\theta'_a)$.
In the collinear limit, where the momentum transfer to the atomic system is negligible, $E_a\approx E_\gamma$ is a valid approximation. This is adopted throughout this study.
The variable $\theta_a'$ denotes the polar angle of the ALP measured relative to the direction of the incoming photon. 
Finally, the form factor, $F(t)$, is described using the Helm parameterization:
\begin{equation}
    F(t)=\frac{3j_1(\sqrt{|t|}R_1)}{\sqrt{|t|}R_1}\exp\left(-\frac{|t|s^2}{2} \right)\,,
\end{equation}
where $j_1$ is the spherical Bessel function, $s=0.9$~fm, and $R_1=\sqrt{(1.23A^{1/3}-0.6)^2+2.18}$~fm, as per Ref.~\cite{Lewin:1995rx}. 
Here, $A$ denotes the atomic-mass number of the target material.

Inside the target material, the Primakoff process competes with SM processes such as pair production and photoelectric absorption. Thus, the probability of ALP production, denoted $P_{\rm prod}$, is determined by the ratio of the total ALP production cross-section to the total cross-section of SM interactions $\sigma_{\rm SM}$:
\begin{equation}
    P_{\rm prod}=\frac{1}{\sigma_{\rm SM}+\sigma_P}\int d\theta'_a \frac{d\sigma_P}{d\theta'_a}\,,
\end{equation}
where $\sigma_{\rm SM}$ can be found in Ref.~\cite{xcom}. This framework forms the basis for evaluating ALP production in experimental environments. Here, the limits of the angular integration depend on the momentum of the incoming photon and the detector geometry. We follow the procedure delineated in Ref.~\cite{Jang:2022tsp}, assuming a similar geometry of the detector. The angular acceptance is evaluated for the actual $\hbox{10 cm}\times\hbox{10 cm}$ front face of the ECAL, requiring both decay photons to enter it.

Once produced, ALPs must travel toward the decay volume without disintegrating and decaying within it. Consequently, the overall detection probability of ALP signals is governed by the ALP's lifetime. Under the interaction Lagrangian in Eq.~\eqref{eq:lagrangian}, the decay width for the $a\to \gamma\gamma$ process is given by
\begin{equation}
    \Gamma_a=\frac{g_{a\gamma\gamma}^2m_a^3}{64\pi}
\end{equation}
which corresponds to the laboratory-frame mean decay length $\Tilde{\ell}$, expressed as 
\begin{equation}
    \Tilde{\ell}\approx 0.1~{\rm cm}\times\left( \frac{10^{-3}\GeV^{-1}}{g_{a\gamma\gamma}}\right)^2\left(\frac{50\MeV}{m_a} \right)^3\left(\frac{\gamma_a}{3}\right),
\end{equation}
where $\gamma_a$ is the ALP's boost factor. As indicated by this expression, ALPs with $m_a\sim 50$\MeV and $g_{a\gamma\gamma}\sim 10^{-3}\GeV^{-1}$, which remain unconstrained, have very short mean decay lengths. Thus, placing the detector system in close proximity to the source point is crucial for effectively exploring the prompt-decay regime.

The signal detection probability, denoted $P_{\rm det}$, can be calculated using the laboratory-frame mean decay length:
\begin{equation}
    P_{\rm det}=\exp\left(-\frac{D}{\tilde{\ell}} \right) \left[ 1-\exp\left(-\frac{L}{\tilde{\ell}} \right) \right], \label{eq:pdet}
\end{equation}
where $D$ represents the distance from the signal production point to the near edge of the decay volume, and $L$ is the length of the decay volume along the beam direction ($L=30$~cm, the length of the decay chamber described in Sec.~\ref{sec:experiment}).

The expected number of ALP decay signal events $N_{\rm eve}$ in a detector is given by
\begin{equation}
    N_{\rm eve}=N_{\gamma}P_{\rm prod}P_{\rm det}\,,
\end{equation}
where $N_\gamma$ represents the total number of source particles, specifically photons in this context, produced inside the beam target or dump. A straightforward method to determine $N_\gamma$ is by using a dedicated beam-target simulation, for which we utilize \textsc{Geant4}~\cite{GEANT4:2002zbu} throughout this study.

\section{DAMSA at LESA}\label{sec:experiment}

\begin{figure*}[t]
    \centering
    \includegraphics[width=1.0\linewidth]{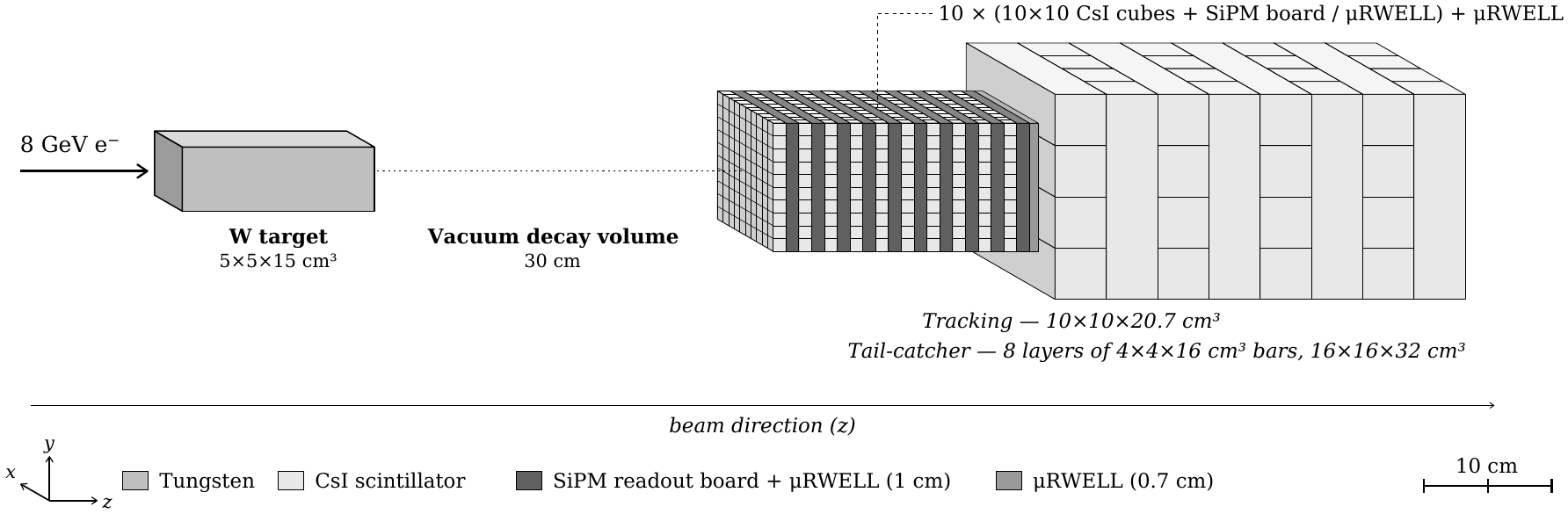}
    \caption{Schematic of the experimental setup, drawn to scale (oblique view from
upstream; beam along $z$). The 8\GeV electron beam impinges on a
$5\times5\times15$~cm$^3$ tungsten target, which is followed by a 30~cm vacuum decay
volume and the detector. The tracking calorimeter ($10\times10\times20.7$~cm$^3$)
consists of ten layers, each a $10\times10$ array of 1~cm$^3$ CsI cubes followed by a 0.3~cm SiPM readout board and a 0.7~cm $\mu$RWELL, plus an additional 0.7~cm $\mu$RWELL after the
last layer. It is followed directly by a tail-catcher ($16\times16\times32$~cm$^3$) of
eight layers of four $4\times4\times16$~cm$^3$ CsI bars, with alternating $x$/$y$
orientation in successive layers. Each cube is read out by one SiPM and each bar by two
SiPMs, giving $10\times100 = 1000$ channels in the tracking calorimeter,
$8\times4\times2 = 64$ in the tail-catcher, and 1064 SiPM channels in total.}
    \label{fig:design}
\end{figure*}

The DAMSA experiment proposed here starts with an electron beam striking a target, followed by a vacuum decay chamber positioned immediately downstream. An ECAL module, designed to detect photons and electrons, is placed after the decay chamber. The experimental setup is illustrated in Fig.~\ref{fig:design}, with each component described in detail below. 

\begin{itemize}
\item[$a$)]{\bf Beam:} We consider the LESA beamline at SLAC~\cite{Markiewicz:2022pgr}, which delivers electrons from the superconducting LCLS-II linac to End Station A. With the LCLS-II-HE upgrade, the beam energy reaches 8\GeV, and bunches are extracted to End Station A by a kicker operating at up to 929~kHz~\cite{Markiewicz:2022pgr}. As the nominal operating point, we assume $10^4$ electrons on target (EOT) per pulse with a pulse separation of $10~\mu{\rm s}$, i.e., a 100~kHz pulse rate. With this spacing, the particles escaping the target reach the detector within $\sim1~\mu{\rm s}$, so that neutrons and other particles from one pulse do not pile up in the next. Only low-energy neutrons scattered back from the hall walls, together with the photons and electrons they induce, arrive later, and their contribution to the pile-up occupancy at the detector is negligible (see Sec.~\ref{sec:bg}). 

\hspace{0.35cm} The DAMSA baseline at LESA operates at 1~kHz, accumulating $1.5\times10^{14}$~EOT in about 6 months of beam time; since beam-related neutrons are expected to dissipate within $\sim1~\mu{\rm s}$, the rate can be increased to 100~kHz, reaching $\sim10^{16}$~EOT over a similar period~\cite{DAMSA:2026wp}. We adopt a total exposure of $10^{16}$~EOT, corresponding to $10^{12}$ pulses or $\sim10^{7}$~s of operation at 100~kHz. We further assume the upgraded LESA configuration with a beam spot smaller than $250~\mu$m, including jitter~\cite{Markiewicz:2022pgr}, which is essential for the vertex and pointing requirements of Sec.~\ref{sec:background-rejection}.

\item[$b$)]{\bf Target:} The target of the proposed DAMSA consists of a tungsten block measuring $5~{\rm cm}\times 5~{\rm cm}$ in the transverse direction and 15~cm along the beam direction, corresponding to approximately $43\,X_0$ and $1.5\,\lambda_I$.

\item[$c$)]{\bf Vacuum decay chamber:} Positioned immediately downstream of the target, it facilitates the decay of unstable dark-sector particles within its volume. The decay vertex is reconstructed using the tracking calorimeter, which helps reduce backgrounds from random overlaps of photons generated by neutron interactions requiring material interactions. The vacuum chamber has a 20~cm diameter to provide adequate angular coverage for capturing a significant fraction of ALPs produced in the target. Its 30~cm length, which defines the decay length $L$ in Eq.~\eqref{eq:pdet}, ensures sufficient separation between the decay products for reconstruction in the downstream ECAL.

\item[$d$)]{\bf Electromagnetic calorimeter:} We envision a 4D undoped CsI crystal
total absorption ECAL with a $10~{\rm cm}\times10~{\rm cm}$ front face and a total
length of 52.7~cm, consisting of two longitudinal sections (see Fig.~\ref{fig:design}).
The first section is a tracking calorimeter made of ten layers, each a $10\times10$
array of $1\times1\times1~{\rm cm}^3$ cubes followed by a SiPM readout board and a
tracking layer. Since the signal photons are highly boosted, the diphoton opening angle is only tens of
mrad, so that reconstructing the individual photon directions requires an angular
resolution of a few mrad, which the calorimeter alone cannot provide.
To address this, each tracking layer is equipped with a strip-type readout plane, either
an MPGD, such as a $\mu$RWELL, or a silicon strip detector. In the baseline configuration, each
$10\times10$~cm$^2$ plane provides 128 $x$ and 128 $y$ strips (0.78~mm pitch); with
charge-sharing readout, the expected position resolution is $\sim$100~$\mu$m, which yields
an intrinsic angular resolution of a few mrad when the conversion pair is fitted over
three consecutive planes. 

\hspace{0.35cm} The tracking section converts more than 98\% of the signal
photons. The CsI cubes act as both the conversion absorber and the calorimeter, measuring the
energy deposited by the showering photons and electrons cube by cube, while the
$e^+e^-$ pairs from the photon conversions are tracked through the downstream strip
planes to reconstruct the photon directions. A \textsc{Geant4} simulation confirms
that the two photons of a collimated signal diphoton are resolved in the strip planes,
whose first planes after the conversions are only lightly affected by the developing
showers. An additional readout plane
after the last CsI layer ensures that photons converting in the final layer are also
measured at two points. The overall angular resolution, including multiple scattering of
the conversion electrons in the CsI, will be determined with full simulation.

\hspace{0.35cm} The last section is a 32~cm deep tail-catcher with a $16~{\rm cm}\times16~{\rm cm}$ cross section, made of eight alternating layers of four $4\times4\times16~{\rm cm}^3$ bars. In total, the ECAL contains 1,032 crystals read out by 1,064 SiPM channels (one per cube and two per bar), together with 2,816 strip channels, enabling precise reconstruction of individual photon shower positions, energies, directions, and times of arrival. Additionally, we expect that this configuration allows for accurate determination of the decay vertex position from which the two decay products originate.

\item[$e$)]{\bf Readout:} The bars are read out by silicon photomultipliers (SiPMs) at both ends and each cube by a single SiPM, and the signals are digitized with waveform digitizers, providing the energy and arrival time of each hit. The fast scintillation of undoped CsI ($\sim10$~ns decay time) provides precise hit timing within the $\sim1~\mu{\rm s}$ signal window.

\end{itemize}

\section{Background Analyses} \label{sec:bg}

We are now in a position to discuss potential backgrounds to the ALP-induced (displaced) diphoton signature; they are categorized into three
classes.
(i)~\emph{Detector occupancy} from beam-induced leakage particles entering
the calorimeter within the signal window. This is the pile-up (PU)
environment. It is not expected to form signal candidates, since leakage hadrons are separated from photons by their shower profiles (Sec.~\ref{sec:leakage}), but it biases and
smears the reconstructed photon energies.
(ii)~\emph{Correlated} diphoton backgrounds, in which both photons originate
from a single decay and therefore share a true vertex. The dominant source
is $K_S^0\to\pi^0\pi^0$ decays in the downstream decay volume, followed by
$\pi^0\to\gamma\gamma$; photons from $\Lambda^0\to n\pi^0$ decays are
kinematically excluded by the photon-energy selection
(Sec.~\ref{sec:background-rejection}).
(iii)~\emph{Accidental} (combinatorial) backgrounds, in which two
reconstructed photon candidates from independent sources fall within the same
pulse. These include photons from different strange-hadron decays and
non-$\pi^0$ photons.
The distinction between the last two classes motivates the event selection:
vertex and distance of closest approach (DCA) requirements suppress
accidental pairs, whereas the photon-energy and diphoton-pointing
requirements are essential for correlated backgrounds.
All simulations use \textsc{Geant4}~\cite{GEANT4:2002zbu} with the
\texttt{FTFP\_BERT\_HP} reference physics list. The PU environment is
evaluated with a full-geometry simulation of the beam line and detector,
and the diphoton backgrounds with a dedicated weighted simulation
(Sec.~\ref{sec:diphoton-bkg}). Unless stated otherwise,
yields are normalized to the exposure of $10^{16}$~EOT.

\subsection{Target and Beam-Induced Leakage}\label{sec:leakage}

The DAMSA target is a $5\times5\times15~\mathrm{cm}^{3}$ tungsten block, corresponding to approximately $43\,X_0$ and $1.5\,\lambda_I$. The $8\GeV$ electron beam develops a fully contained electromagnetic shower, and the bremsstrahlung photons drive both the ALP signal production and the photoproduction of hadrons. Because the target is only $\sim1.5$ interaction lengths deep, a non-negligible fraction of the photoproduced hadrons leaks out of its downstream face.  Neutrons are the most abundant species leaking from the target above $10\MeV$. The comparable photon multiplicity in Table~\ref{tab:pu_rates} at this threshold arises mostly from photons induced by neutron interactions in the material surrounding the target and the detector, rather than from photons escaping the target directly. Above $100\MeV$, charged particles and neutrons dominate, whereas the photon component is almost entirely absorbed. The charged component is dominated by protons, followed by charged pions.

\begin{figure}[t]
    \centering
    \includegraphics[width=\linewidth]{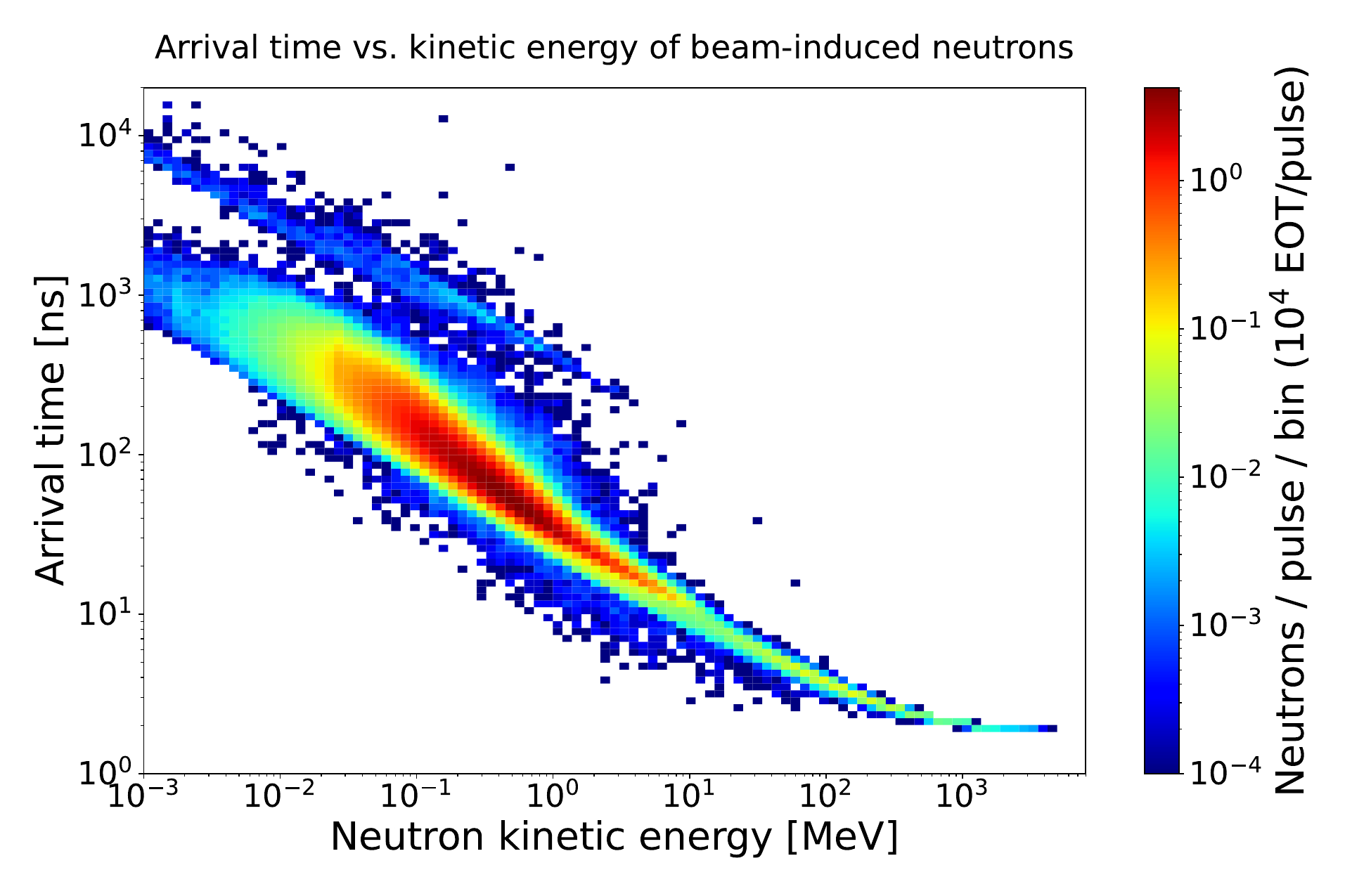}
    \caption{Arrival time after the beam pulse versus kinetic energy of
    beam-induced neutrons entering the $10~{\rm cm}\times10~{\rm cm}$ front face of the detector, normalized per pulse of
    $10^{4}$~EOT and averaged over the $10^{4}$ simulated pulses
    ($10^{8}$~EOT in total) of Table~\ref{tab:pu_rates}. The lower band
    corresponds to neutrons escaping the target directly, which arrive within
    about $1~\mu{\rm s}$; the upper band corresponds to neutrons scattered back
    from the hall walls, which arrive mostly within a few $\mu{\rm s}$. Only $\sim10^{-3}$ neutrons per pulse, all with kinetic energies below
    $\sim10$~keV, arrive later than the $10~\mu{\rm s}$ pulse spacing, so that
    their contribution to the PU of the following pulse is negligible.}
    \label{fig:neutron-time-energy}
\end{figure}

As discussed earlier, PU is a major concern in DAMSA due to the proximity of the detector to the target, and its severity depends largely on the number of electrons per pulse and the pulse repetition rate. 
In the very short-baseline beam-dump configuration, most leakage particles of a pulse reach the detector and deposit their energies within $\sim1~\mu{\rm s}$, while slow neutrons, in particular those scattered back from the hall walls, arrive later; if the following pulse arrived too early, they would pile up in its signal window. To control PU, the experiment combines a moderate beam intensity of $10^4$~EOT per pulse with a pulse separation of $10~\mu{\rm s}$, sufficiently longer than the neutron clearing time, i.e., the time within which the neutrons escaping the target ($\sim1~\mu{\rm s}$) and those scattered back from the hall walls (a few~$\mu{\rm s}$) reach the detector (Fig.~\ref{fig:neutron-time-energy}), so that each pulse is effectively isolated from its neighbors. This pulse spacing is therefore a key element of the experimental configuration. 

To evaluate the PU environment at this operating point, $10^{4}$ pulses, 
corresponding to a total exposure of $10^{8}$~EOT, are generated and propagated through the full geometry, including the detector and the concrete walls of the experimental hall. We summarize the resulting particle multiplicities in Table~\ref{tab:pu_rates}. Each pulse is followed over the full $10~\mu{\rm s}$ pulse period, including the delayed contributions of neutrons scattered back from the hall walls and of photons and electrons induced by neutron interactions.  The neutron contribution is dominated by neutrons of $0.1$--$1$~MeV entering the detector within $\sim50$--200~ns of the beam pulse, as shown in Fig.~\ref{fig:neutron-time-energy}. Only $\sim10^{-3}$ neutrons per pulse, with energies of a few keV, arrive after the next pulse; together with the photons and electrons they induce, they do not affect the pulse-to-pulse PU, confirming that the $10~\mu{\rm s}$ spacing is sufficient to isolate consecutive pulses. The quoted multiplicities count every particle entering the $10~{\rm cm}\times10~{\rm cm}$ front face of the detector within this period, whereas the experiment will use a signal window of about $1~\mu{\rm s}$ around the prompt beam arrival~\cite{DAMSA:2026wp}. Particles entering through the sides of the detector are not included, as they can be suppressed by shielding materials surrounding the detector. The PU occupancy and the associated energy deposition, within the signal window, are therefore smaller than quoted, and the numbers in Table~\ref{tab:pu_rates} can be considered conservative. 

Photons and neutrons dominate the low-energy spectrum, while above $500\MeV$ the residual flux is reduced to a fraction of a particle per pulse for all three categories, indicating that the operating point yields a tractable PU environment for the downstream signal selection. No photon above $1.5\GeV$ is recorded in this sample, since the high-energy photons are absorbed in the $43\,X_0$ target; the rare high-energy photons from strange-hadron decays in the decay volume lie below the sensitivity of this sample and are estimated with a different method in Sec.~\ref{sec:diphoton-bkg}.

Leakage hadrons (e.g., $n$, $p$, and $\pi^\pm$) above the photon-energy threshold could mimic photon candidates, but a good photon--hadron discrimination is expected from the shower profiles measured by the longitudinally segmented ECAL. Moreover, any single photon leaking from the target cannot form a vertex inside the decay volume.

\begin{table}[t]
    \centering
    \caption{PU particle multiplicity per pulse entering the $10~{\rm cm}\times10~{\rm cm}$ front face of the detector, counted over the full $10~\mu{\rm s}$ pulse period and hence conservative with respect to the $\sim1~\mu{\rm s}$ signal window, at the nominal operating point of $10^{4}$~EOT per pulse and $10~\mathrm{\mu s}$ pulse separation, evaluated from a simulation of $10^{4}$ independently simulated pulses corresponding to a total exposure of $10^{8}$~EOT. Values are reported as mean~$\pm$~standard deviation, where the standard deviation denotes the pulse-to-pulse fluctuation. No photon above $1.5\GeV$ is recorded in the $10^{4}$ simulated pulses, giving the quoted 90\%~C.L. upper limits. Photons above $2\GeV$ from strange-hadron decays, expected at only $\sim10^{-5}$ per pulse, are below the sensitivity of this sample and are evaluated with a dedicated weighted simulation (Sec.~\ref{sec:diphoton-bkg}).}
    \label{tab:pu_rates}
    \begin{tabular}{lccc}
        \hline\hline
        ~~~Threshold~~~ & ~~~Charged~~~ & ~~~Photon~~~ & ~~~Neutron~~~ \\
        \hline
        $E > 10\MeV$  & $0.29 \pm 0.5$ & $2.0 \pm 1$ & $1.9 \pm 1$ \\
        $E > 100\MeV$ & $0.24 \pm 0.5$ & $0.0024 \pm 0.05$ & $0.72 \pm 0.9$ \\
        $E > 500\MeV$ & $0.13 \pm 0.4$ & $0.00020 \pm 0.01$ & $0.11 \pm 0.3$ \\
        $E > 1.5\GeV$ & $0.032 \pm 0.2$ & $<2.3\times10^{-4}$ & $0.021 \pm 0.1$ \\
        $E > 2\GeV$   & $0.017 \pm 0.1$ & $<2.3\times10^{-4}$ & $0.011 \pm 0.1$ \\
        \hline\hline
    \end{tabular}
\end{table}

\subsection{PU Effects on Detector Performance}
PU particles entering the same CsI cells as a signal shower add energy to the reconstructed shower. We quantify this effect by the signal energy purity,
\begin{equation}
    \mathcal{P} \equiv \frac{E_{\mathrm{dep}}^{\mathrm{signal}}}{E_{\mathrm{dep}}^{\mathrm{signal}} + E_{\mathrm{dep}}^{\mathrm{PU}}},
    \label{eq:purity}
\end{equation}
where $E_{\mathrm{dep}}^{\mathrm{signal}}$ is the energy deposited by the signal photon shower and $E_{\mathrm{dep}}^{\mathrm{PU}}$ is the energy deposited in the same cells by PU particles. The purity is evaluated for monoenergetic photons overlaid with the nominal PU environment, as summarized in Table~\ref{tab:purity}. Even with this conservative overlay, which includes all particles of the $10~\mu{\rm s}$ pulse period, the purity is about $0.80$ at $2\GeV$ and increases with energy, so that signal photons passing the $E_\gamma>2\GeV$ selection are reconstructed with a PU contamination of about $20\%$ on average. A large part of this contamination is collected by the $4\times4\times16~{\rm cm}^3$ bars of the tail-catcher, which integrate PU energy over a large volume; with a finer tail-catcher granularity, the purity at $2\GeV$ increases to $0.94$. We therefore expect that signal photons can be reliably reconstructed in the PU environment. 

\begin{table}[hb]
    \centering
    \caption{Signal energy purity $\mathcal{P}$, defined in Eq.~\eqref{eq:purity}, evaluated for several monoenergetic signal photons with the nominal PU overlay at $10^{4}$~EOT per pulse. For each photon energy, the mean and standard deviation are reported over $10^{3}$ simulated signal events with independent PU overlays.}
    \label{tab:purity}
    \begin{tabular}{ccc}
        \hline\hline
        ~~~$E_{\gamma}$~~~ & ~~Mean~~ & ~~~$\sigma$~~~ \\
        \hline
        $2$\GeV   & $0.80$ & $0.050$ \\
        $4$\GeV   & $0.88$ & $0.033$ \\
        $6$\GeV   & $0.91$ & $0.025$ \\
        \hline\hline
    \end{tabular}
\end{table}

\subsection{Signal-Like Diphoton Backgrounds}\label{sec:diphoton-bkg}

As mentioned earlier, some of the hadrons escaping the target can give rise to signal-mimicking events. These hadrons are produced predominantly in the downstream part of the target through interactions of secondary particles generated in the beam-induced shower.
We identify the following two strange-hadron processes as the dominant background sources,
\begin{eqnarray}
    K_S^0 &\to& \pi^0\pi^0 \to 4\gamma, \\
    \Lambda^0 &\to& n \pi^0 \to n \gamma\gamma,
\end{eqnarray}
for which we perform a more detailed analysis.

Unlike the PU study of Table~\ref{tab:pu_rates}, which is based on a full-geometry simulation of $10^{8}$~EOT, these rare diphoton backgrounds are estimated with a completely different method, a dedicated fast weighted simulation normalized to $10^{16}$~EOT. 
Photons above $2\GeV$ from strange-hadron decays occur at a rate of only $\sim10^{-9}$ per EOT and are therefore not expected in the $10^{8}$~EOT sample of Table~\ref{tab:pu_rates}.
Since a direct simulation of $10^{16}$~EOT is not feasible, we adopt a two-step weighted simulation. The photon spectrum from the electron-beam target simulation is used to reweight monochromatic photon simulations, thereby obtaining the forward $K_S^0$ and $\Lambda^0$ yields.  
The strange hadrons escaping the target are then decayed according to their physical branching fractions, and their decay photons are propagated to the detector. Each photon is assigned its corresponding $10^{16}$-EOT weight; correlated pairs are formed within one parent decay. The high-energy tail is extrapolated with a fitted spectrum, and the fit variation is included as a systematic uncertainty.

\begin{table}[tb]
\caption{
Predicted detector-entering photon yields for $10^{16}$~EOT.
The non-$\pi^0$ yield above $2\GeV$ is obtained from the fitted
high-energy spectrum.
}
\label{tab:photon-yields}
\begin{ruledtabular}
\begin{tabular}{lcc}
Source &
\multicolumn{2}{c}{Entering photons} \\
\cline{2-3}
& $E_\gamma>0.5\GeV$ & $E_\gamma>2\GeV$ \\
\hline
$K_S^0\to\pi^0\pi^0$ &
$3.97\times10^{8}$ &
$1.06\times10^{7}$ \\
$\Lambda^0\to n\pi^0$ &
$3.53\times10^{7}$ &
$0$\footnote{Kinematically forbidden at the $8\GeV$ beam energy (Sec.~\ref{sec:background-rejection}).} \\
Non-$\pi^0$ photons &
$3.74\times10^{5}$ &
$1.24\times10^{3}$ \\
\end{tabular}
\end{ruledtabular}
\end{table}

\begin{figure}[t]
    \centering
    \includegraphics[width=\linewidth]{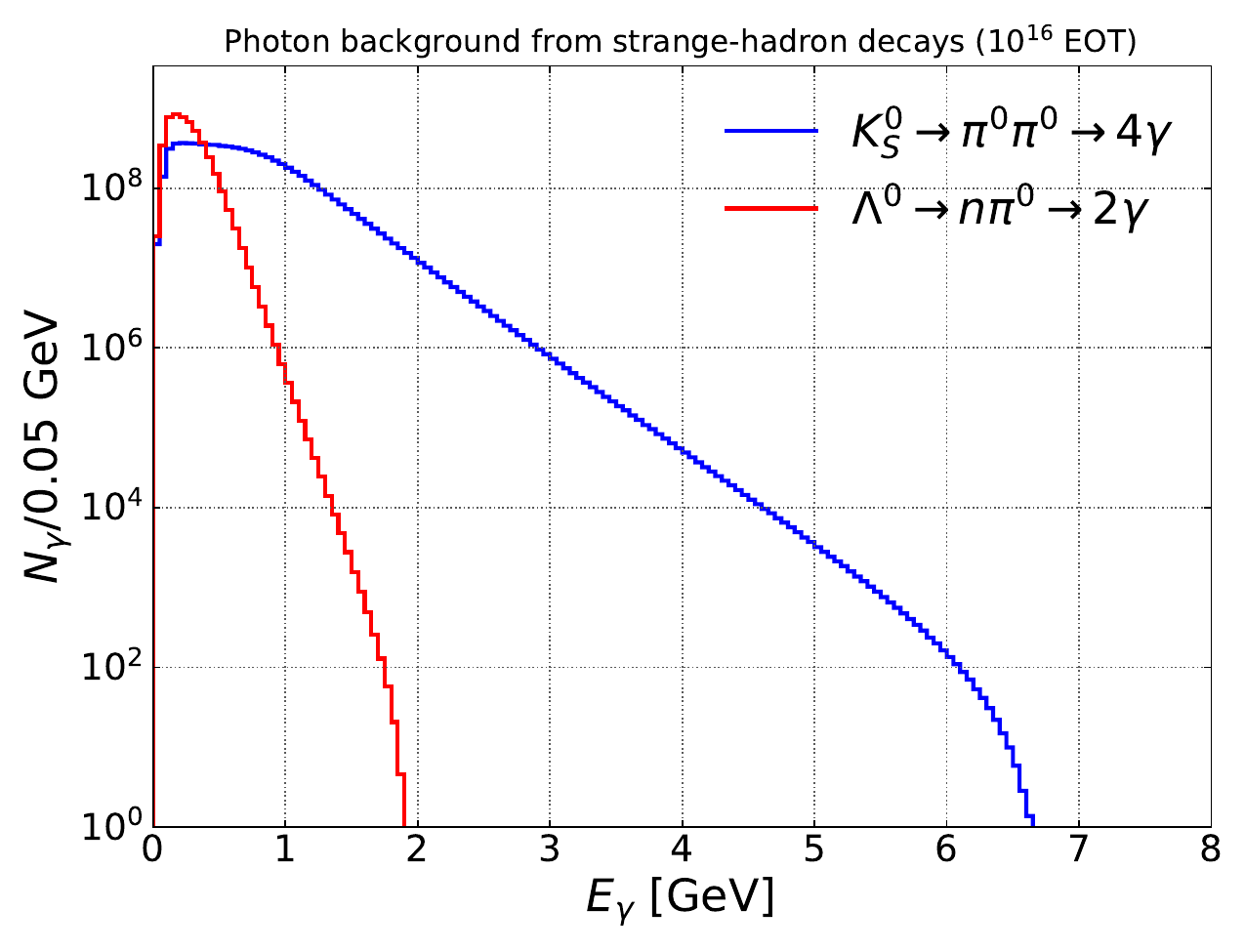}
    \caption{Energy spectra of photons from $K_S^0\to\pi^0\pi^0$ and
    $\Lambda^0\to n\pi^0$ decays, normalized to $10^{16}$~EOT. The $\Lambda^0$-decay
    spectrum ends below the $E_\gamma>2\GeV$ selection threshold.}
    \label{fig:bkg-photons}
\end{figure}

The simulated photon yields entering the $10~\mathrm{cm}\times10~\mathrm{cm}$ detector face, with $E_\gamma>0.5\GeV$ and above the $2\GeV$ selection threshold, are summarized in Table~\ref{tab:photon-yields}. The yields include the physical branching fractions, the probability to decay within the decay volume, and the detector acceptance.
Basically, our simulation suggests that $K_S^0$ decays provide approximately $92\%$ of the simulated strange-decay photon sample above $0.5\GeV$, and essentially all of it above $2\GeV$. 
More specifically, as shown in Fig.~\ref{fig:bkg-photons}, the $\Lambda^0$-decay photon spectrum ends below $2\GeV$, owing to the kinematic limit discussed in Sec.~\ref{sec:background-rejection}, and, as listed in Table~\ref{tab:photon-yields}, the non-$\pi^0$ component is suppressed relative to the $K_S^0$ component by about three orders of magnitude above $0.5\GeV$ and four above $2\GeV$. In other words, potential backgrounds would predominantly originate from $K_S^0$ decays with an $E_\gamma>2\GeV$ selection.

Other strange hadrons can also produce photons inside the decay volume, but their contributions are negligible. Strange baryons decaying into a $\pi^0$, such as $\Sigma^+\to p\pi^0$ and $\Xi^0\to\Lambda\pi^0$, are excluded by the same kinematic argument as $\Lambda^0$ (Sec.~\ref{sec:background-rejection}): the heavy baryon in the final state carries most of the energy, and two photons above $2\GeV$ would require a $\pi^0$ energy above $4\GeV$, which is kinematically inaccessible at this beam energy. The radiative decay $\Sigma^0\to\Lambda\gamma$ yields only a soft photon and feeds into the $\Lambda^0$ yield. The long-lived $K^\pm$ ($c\tau\simeq3.7$~m) and $K_L^0$ ($c\tau\simeq15.3$~m) mesons are produced at rates comparable to $K_S^0$ and have similar branching fractions into final states with $\pi^0$, but they rarely decay inside the 30~cm decay volume, which suppresses their contribution by about two orders of magnitude or more relative to $K_S^0$; their decay photons are, moreover, subject to the same kinematic selections as those from $K_S^0$ decays.

\subsection{Preselection and Background Rejection}
\label{sec:background-rejection}

The preselection requires two detector-entering photons with $E_\gamma>2\GeV$, which kinematically removes the $\Lambda^0\to n\pi^0\to n\gamma\gamma$ contribution.  In the $\Lambda^0$ rest frame the $\pi^0$ receives an energy of only $\simeq170\MeV$, as the neutron carries most of the $\Lambda^0$ mass, so that in the laboratory frame the $\pi^0$ takes at most $\sim25\%$ of the $\Lambda^0$ energy.  Since the $\Lambda^0$ is produced by an $8\GeV$ beam, the $\pi^0$ energy is limited to $\lesssim2\GeV$, and none of its decay photons can exceed the $2\GeV$ threshold.  Before vertex and pointing selections, the weighted simulation predicts $1.016\times10^{5}$ correlated same-parent diphoton candidates per $10^{16}$~EOT, all from $K_S^0$ decays.

The vertex and DCA selections require the two photons to originate from a common vertex inside the decay volume: the reconstructed vertex must satisfy $0<z_{\rm vtx}<30~\mathrm{cm}$ and $R_{\rm vtx}<1~\mathrm{cm}$, together with ${\rm DCA}_{\gamma\gamma}<1~\mathrm{cm}$.  Photons from a single $K_S^0$ decay share a true common vertex and naturally pass the vertex-$z$ and DCA selections, while the transverse-vertex requirement also rejects $K_S^0$ mesons scattered off the beam axis. In this study, the selections are applied to the generator-level photon kinematics; the effect of the detector resolution on the vertex, DCA, and pointing variables will be determined with a full detector-response simulation.

\begin{figure}[t]
    \centering
    \includegraphics[width=\linewidth]{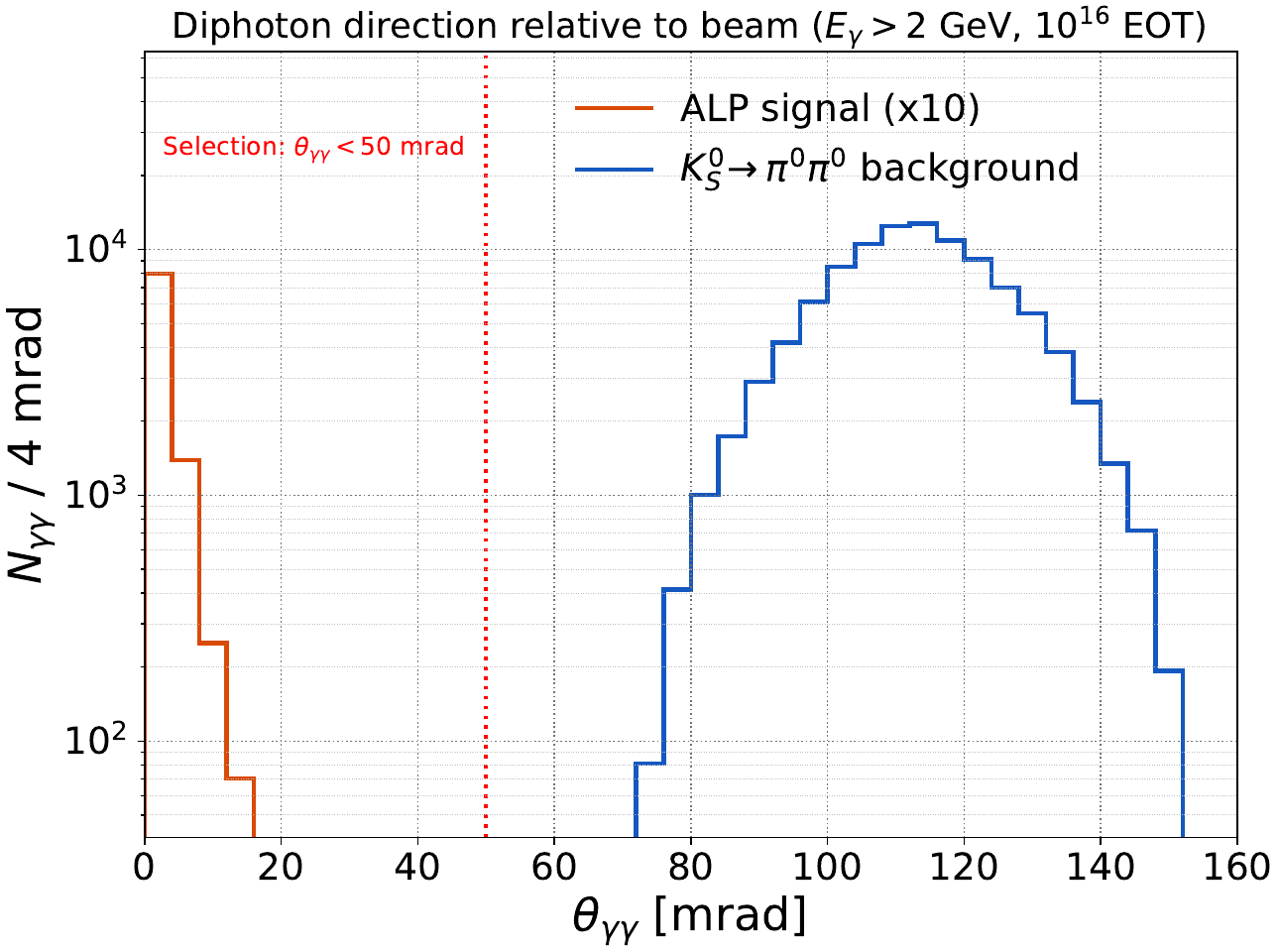}
    \caption{Diphoton direction relative to the beam axis, $\theta_{\gamma\gamma}$, for
    the ALP signal with $m_a=50\MeV$ and $g_{a\gamma\gamma}=10^{-3}\GeV^{-1}$ (scaled by 10)
    and the correlated $K_S^0\to\pi^0\pi^0$ background, at the generator level,
    with both photons satisfying $E_\gamma>2\GeV$, normalized to $10^{16}$~EOT. The
    requirement $\theta_{\gamma\gamma}<50$~mrad, indicated by the dashed line, lies in
    the gap between the two distributions.}
    \label{fig:theta-bkg}
\end{figure}

The diphoton direction provides the strongest discrimination against the remaining correlated background. Signal ALPs traverse the target without interactions and retain a forward direction. In the \textsc{Geant4} simulation, background hadrons typically scatter in the target before exiting, broadening the direction of their decay photons. As shown in Fig.~\ref{fig:theta-bkg}, the signal is concentrated below $\sim20$~mrad, whereas the $K_S^0$ background lies between about 70 and 150~mrad. The requirement $\theta_{\gamma\gamma}<50$~mrad lies in the gap between the two distributions and therefore suppresses the correlated strange-hadron decays while retaining the signal. Since the intrinsic angular resolution of the tracking calorimeter is a few mrad (see Sec.~\ref{sec:experiment}), small compared with the separation on either side of the requirement, this discrimination is expected to be preserved after detector effects.

Table~\ref{tab:ks-same-parent-cutflow} shows the cumulative cutflow for
same-parent $K_S^0\to\pi^0\pi^0$ candidates.  The vertex-$z$ and DCA
requirements have no effect on this correlated background, as expected.
The transverse-vertex and diphoton-direction requirements provide the
dominant rejection.  No same-parent candidate survives the final pointing
requirement.  The $3.56\times10^{4}$ expected candidates passing the transverse-vertex
requirement are obtained from about $4.8\times10^{3}$ simulated events, each
carrying a weight of 2.4--20.5 (7.4 on average).  Among these simulated
events, the smallest diphoton angle is about 70~mrad, well above the
$\theta_{\gamma\gamma}<50$~mrad requirement: the scattering of the parent
hadrons in the target keeps the background away from the forward direction,
so that the pointing requirement acts with a clear margin rather than at the
edge of the background distribution.  The correlated background is therefore
negligible.

Accidental (combinatorial) pairs are formed by photons from independent decays in the same pulse. Since such photons neither share a common vertex nor point back to the target, they are effectively removed by the vertex, DCA, and pointing requirements, and any residual pair would have an invariant mass far above the signal mass range. The accidental background is therefore also negligible.
 As discussed in Sec.~\ref{sec:diphoton-bkg}, the contributions of other strange hadrons, including the long-lived $K^\pm$ and $K_L^0$ mesons, are negligible.

We note that the selection presented here is a common set of requirements applied uniformly over the ALP parameter space and is not optimized for individual parameter points. Since the signal kinematics, such as the photon energies, the diphoton opening angle, and the distribution of decay vertices along the decay volume, vary with $m_a$ and $g_{a\gamma\gamma}$, selections tuned to each mass and coupling hypothesis would further improve the background rejection, or alternatively increase the signal efficiency at a fixed background level.

\begin{table}[tb]
\caption{
Cumulative cutflow for correlated same-parent $K_S^0\to\pi^0\pi^0$ diphoton
candidates with both photons satisfying $E_\gamma>2\GeV$, normalized to
$10^{16}$~EOT, given as value $\pm$ stat.\ $\pm$ syst.  The statistical
uncertainty is obtained from the spread of four independent weighted
Monte-Carlo samples.  The systematic uncertainty corresponds to the
$1.7\%$ difference between the directly simulated and the
high-energy-extrapolated weighted $K_S^0$ spectra. The vertex-$z$ and DCA
requirements are trivially satisfied by same-parent pairs at the generator
level, since the yields already include the decay probability within the
decay volume and both photons originate from the $K_S^0$ decay point.  No
candidate survives the final pointing requirement in the weighted sample.
}
\label{tab:ks-same-parent-cutflow}
\begin{ruledtabular}
\begin{tabular}{lc}
Selection & Yield [$10^{3}$ candidates] \\
\hline
Two photons, $E_\gamma>2\GeV$             & $101.6\pm0.2\pm1.7$ \\
$0<z_{\rm vtx}<30~\mathrm{cm}$            & $101.6\pm0.2\pm1.7$ \\
$R_{\rm vtx}<1~\mathrm{cm}$               & $35.6\pm0.2\pm0.6$ \\
${\rm DCA}_{\gamma\gamma}<1~\mathrm{cm}$  & $35.6\pm0.2\pm0.6$ \\
$\theta_{\gamma\gamma}<50~\mathrm{mrad}$ & $0$ \\
\end{tabular}
\end{ruledtabular}
\end{table}

\section{Expected Sensitivity} \label{sec:result}

Based on our background study explicated in Sec.~\ref{sec:bg}, the following set of selection criteria is motivated:
\begin{itemize}
    \item two reconstructed photons, each with $E_\gamma>2$\GeV;
    \item a diphoton opening angle $\theta_{\rm open}>1^\circ$, for which the two photons are resolved by the strip planes of the tracking calorimeter;
    \item a reconstructed vertex inside the decay volume, $0<z_{\rm vtx}<30$~cm and $R_{\rm vtx}<1$~cm;
    \item ${\rm DCA}_{\gamma\gamma}<1$~cm;
    \item a forward-pointing diphoton direction, i.e., reconstructed ALP direction, $\theta_{\gamma\gamma}<50$~mrad.
\end{itemize}
By applying these criteria, we expect the strange-hadron and accidental diphoton backgrounds to be suppressed to negligible levels, and the PU from soft particles to have minimal impact on signal event identification. 
We emphasize that, in addition to the above-listed selection cuts, further posterior cuts---such as arrival-time difference and trace-back analysis---devised in Ref.~\cite{Jang:2022tsp} for the same physics case, can also be applied to ensure backgrounds remain negligible while preserving signal events, as the design specifications of the proposed electromagnetic calorimeter support the imposition of these cuts. 

The photon flux in the target as a function of energy and angle is estimated using \textsc{Geant4}~\cite{GEANT4:2002zbu}. Simulations indicate that the mean photon production position is approximately 2~cm from the upstream face of the target, so that the produced ALPs traverse $D\simeq13$~cm of tungsten before reaching the decay volume.

\begin{figure}[t]
    \centering
    \includegraphics[width=\linewidth]{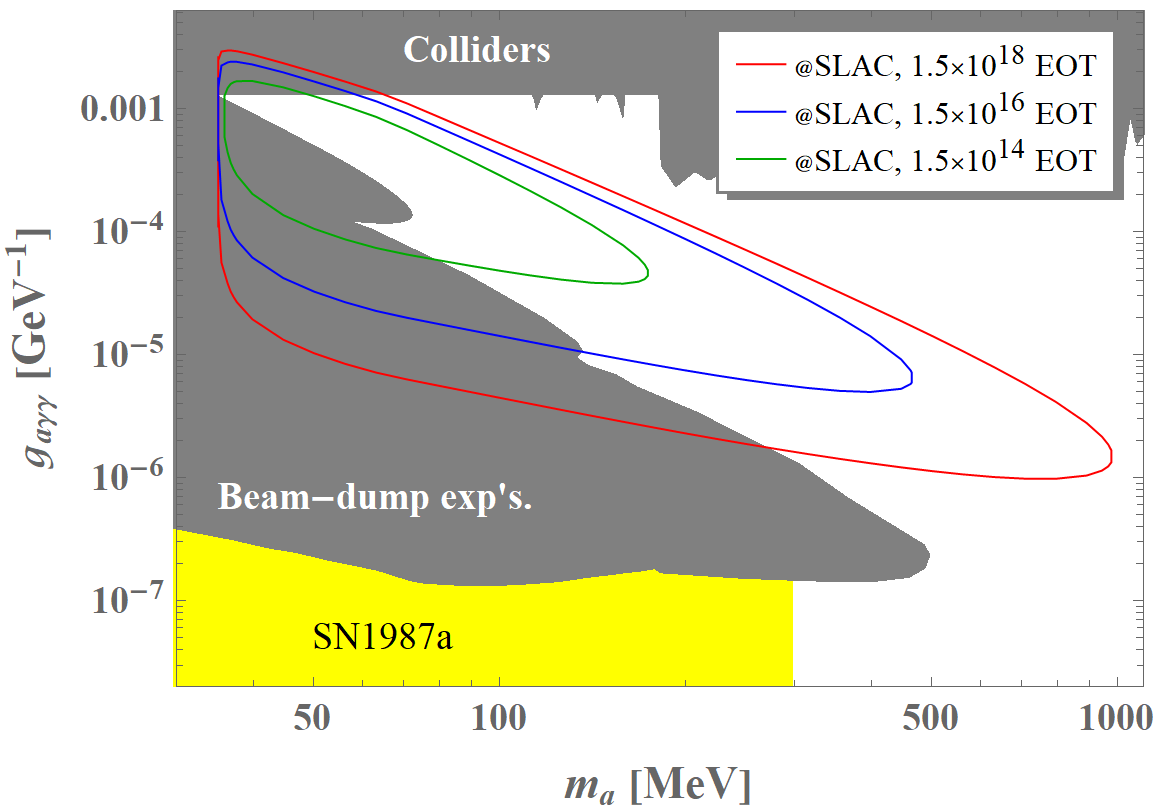}
    \caption{Expected 90\% C.L. sensitivity of DAMSA at the 8\GeV LESA beam to ALP coupling to photons, for $1.5\times10^{14}$ (green), $1.5\times10^{16}$ (blue), and $1.5\times10^{18}$ (red)~EOTs. The gray regions are excluded by existing beam-dump and collider experiments, and the yellow region by SN1987a. Both photons are required to have $E_\gamma>2$\GeV with an opening angle larger than $1^\circ$, and the ALP direction must satisfy $\theta_{\gamma\gamma}<50$~mrad.}
    \label{fig:sense}
\end{figure}

Figure~\ref{fig:sense} shows the expected sensitivity of DAMSA at LESA in the $(m_a, g_{a\gamma\gamma})$ plane for three exposures: $1.5\times10^{14}$~EOT, corresponding to the 1~kHz baseline run of about 6 months of beam time~\cite{DAMSA:2026wp}; $1.5\times10^{16}$~EOT, corresponding to the same run period at 100~kHz; and $1.5\times10^{18}$~EOT, shown to illustrate the ultimate reach of the approach, which would require higher beam intensities and correspondingly improved PU mitigation beyond the configuration considered here. The contours correspond to 90\% C.L., obtained under the background-free assumption supported by Sec.~\ref{sec:bg}, i.e., requiring 2.3 signal events.\footnote{Although the background yields in Sec.~\ref{sec:bg} are normalized to $10^{16}$~EOT, scaling them to $1.5\times10^{16}$~EOT does not change the conclusion that the search is background-free after the full selection.} 
With the upgraded LESA beam spot of less than $250~\mu$m~\cite{Markiewicz:2022pgr}, true signal vertices lie within $\sim1$~mm of the beam axis, since the source photons with $E_\gamma>4$\GeV are produced early in the shower with angular spreads of a few mrad, and the vertex and DCA requirements are therefore taken to be fully efficient for signal at the generator level considered here. The gray regions are excluded by previous beam-dump and collider experiments~\cite{Fortin:2021cog}, and the yellow region by SN1987a~\cite{Payez:2014xsa}.

The sensitivity region takes the characteristic shape of prompt-decay searches. Its upper boundary is set by ALPs decaying inside the target before reaching the decay volume, which is pushed to larger couplings due to the very short baseline. Its lower boundary is set by the production rate and by the decay probability within the 30~cm decay volume, and it improves with exposure. Even the $1.5\times10^{14}$~EOT baseline run reaches unexplored parameter space for $m_a\sim 40$--$180$\MeV and $g_{a\gamma\gamma}\sim 4\times10^{-5}$--$10^{-3}\GeV^{-1}$. With $1.5\times10^{16}$~EOT, the reach extends to $m_a\approx 470$\MeV and down to $g_{a\gamma\gamma}\approx 5\times10^{-6}\GeV^{-1}$, and with $1.5\times10^{18}$~EOT to $m_a\approx 1$\GeV and $g_{a\gamma\gamma}\approx 10^{-6}\GeV^{-1}$, covering a large portion of the gap between the existing beam-dump and collider constraints. The sharp low-mass edge is kinematic. In the small-angle limit, $m_a^2\simeq E_1E_2\,\theta_{\rm open}^2$, and since both photon energies $E_{1,2}$ must exceed 2\GeV, the opening angle can exceed $1^\circ$ only if $m_a\gtrsim 2\GeV\times 1^\circ\simeq 35$\MeV. 

\section{Conclusions} \label{Sec:conclusions}

This study has explored the potential of probing new physics, particularly light bosonic mediators such as ALPs, through short-baseline beam-dump experiments. Building on the DAMSA framework, we have shown that a compact, cost-effective setup at an 8\GeV electron beam dump offers unique advantages for studying prompt-decay signatures, with backgrounds suppressed to a negligible level by kinematic selections. By focusing on diphoton final states as a benchmark, we have identified strategies to mitigate beam-induced backgrounds and pile-up challenges, paving the way for precise signal identification in light mediator searches.

Consistent with Ref.~\cite{Kim:2024vxg}, our findings highlight that high beam intensities and large detector volumes are not essential for achieving high sensitivity in this parameter space, emphasizing the feasibility of portable, scalable experiments deployable across diverse accelerator facilities. These setups not only complement existing collider and astrophysical searches but also enable exploration of uncharted regions of the ALP parameter space, particularly for $m_a\sim 35$--$470$\MeV and $g_{a\gamma\gamma}\sim5\times10^{-6}$--$10^{-3}\GeV^{-1}$ with $1.5\times10^{16}$~EOT. Future studies can build on this work by refining detector designs applicable to both electron and proton beam-dump facilities, including a detailed full detector-response simulation and a dedicated study of  beam-induced backgrounds, and exploring additional final states such as $e^+e^-$ and $\mu^+\mu^-$, further enhancing our understanding of dark-sector physics such as portal scenarios.

Our study not only demonstrates the feasibility of the proposed electron beam-dump experiment but also provides useful guidance on the detector capabilities and potential upgrades needed to effectively mitigate beam-induced backgrounds and identify new physics signals. These findings can serve as a basis for the design and optimization of future DAMSA experiments and, more broadly, other very short-baseline searches for new physics.

\medskip

\section*{Acknowledgments} 
This article was supported by the computing resources of the Global Science Experimental Data Hub Center (GSDC) at the Korea Institute of Science and Technology Information (KISTI).
The work of HK is supported by the National Research Foundation of Korea (NRF) [RS-2026-25493297 and RS-2024-00350406].
The work of DK is supported in part by the NSF Grant No. PHY-2609913.
The work of JCP is supported by the NRF grant funded by the Ministry of Science and ICT (RS-2024-00356960) and by the Global - Learning \& Academic research institution for Master's/PhD students and Postdocs (G-LAMP) Program of the NRF grant funded by the Ministry of Education (RS-2025-25442707). 
The work of JY is supported by the U.S. Department of Energy under Grant No. DE-SC0011686 and the Korean National Research Foundation grant NRF-RS-2024-00350406.

\bibliography{ref}

@article{Krasznahorkay:2015iga,
    author = "Krasznahorkay, A. J. and others",
    title = "{Observation of Anomalous Internal Pair Creation in Be8 : A Possible Indication of a Light, Neutral Boson}",
    eprint = "1504.01527",
    archivePrefix = "arXiv",
    primaryClass = "nucl-ex",
    doi = "10.1103/PhysRevLett.116.042501",
    journal = "Phys. Rev. Lett.",
    volume = "116",
    number = "4",
    pages = "042501",
    year = "2016"
}

@article{LSND:2001aii,
    author = "Aguilar-Arevalo, A. and others",
    collaboration = "LSND",
    title = "{Evidence for neutrino oscillations from the observation of $\bar{\nu}_e$ appearance in a $\bar{\nu}_\mu$
 beam}",
    eprint = "hep-ex/0104049",
    archivePrefix = "arXiv",
    doi = "10.1103/PhysRevD.64.112007",
    journal = "Phys. Rev. D",
    volume = "64",
    pages = "112007",
    year = "2001"
}

@article{MiniBooNE:2008yuf,
    author = "Aguilar-Arevalo, A. A. and others",
    collaboration = "MiniBooNE",
    title = "{Unexplained Excess of Electron-Like Events From a 1-GeV Neutrino Beam}",
    eprint = "0812.2243",
    archivePrefix = "arXiv",
    primaryClass = "hep-ex",
    reportNumber = "FERMILAB-PUB-08-570, LA-UR-08-07142",
    doi = "10.1103/PhysRevLett.102.101802",
    journal = "Phys. Rev. Lett.",
    volume = "102",
    pages = "101802",
    year = "2009"
}

@article{MiniBooNE:2018esg,
    author = "Aguilar-Arevalo, A. A. and others",
    collaboration = "MiniBooNE",
    title = "{Significant Excess of ElectronLike Events in the MiniBooNE Short-Baseline Neutrino Experiment}",
    eprint = "1805.12028",
    archivePrefix = "arXiv",
    primaryClass = "hep-ex",
    reportNumber = "LA-UR-18-24586, FERMILAB-PUB-18-219-AD-PPD-ND",
    doi = "10.1103/PhysRevLett.121.221801",
    journal = "Phys. Rev. Lett.",
    volume = "121",
    number = "22",
    pages = "221801",
    year = "2018"
}

@article{MiniBooNE:2020pnu,
    author = "Aguilar-Arevalo, A. A. and others",
    collaboration = "MiniBooNE",
    title = "{Updated MiniBooNE neutrino oscillation results with increased data and new background studies}",
    eprint = "2006.16883",
    archivePrefix = "arXiv",
    primaryClass = "hep-ex",
    reportNumber = "LA-UR-20-29235, LA-UR-20-24753, FERMILAB-PUB-20-288-AD-ND",
    doi = "10.1103/PhysRevD.103.052002",
    journal = "Phys. Rev. D",
    volume = "103",
    number = "5",
    pages = "052002",
    year = "2021"
}

@article{Chun:2008by,
    author = "Chun, Eung Jin and Park, Jong-Chul",
    title = "{Dark matter and sub-GeV hidden U(1) in GMSB models}",
    eprint = "0812.0308",
    archivePrefix = "arXiv",
    primaryClass = "hep-ph",
    doi = "10.1088/1475-7516/2009/02/026",
    journal = "JCAP",
    volume = "02",
    pages = "026",
    year = "2009"
}

@inproceedings{Batell:2022xau,
    author = "Batell, Brian and others",
    title = "{Dark Sector Studies with Neutrino Beams}",
    booktitle = "{Snowmass 2021}",
    eprint = "2207.06898",
    archivePrefix = "arXiv",
    primaryClass = "hep-ph",
    reportNumber = "FERMILAB-FN-1180-ND-T",
    month = "7",
    year = "2022"
}

@article{Fortin:2021cog,
    author = "Fortin, Jean-Fran\c{c}ois and Guo, Huai-Ke and Harris, Steven P. and Kim, Doojin and Sinha, Kuver and Sun, Chen",
    title = "{Axions: From magnetars and neutron star mergers to beam dumps and BECs}",
    eprint = "2102.12503",
    archivePrefix = "arXiv",
    primaryClass = "hep-ph",
    reportNumber = "MI-TH-214,INT-PUB-21-004",
    doi = "10.1142/S0218271821300020",
    journal = "Int. J. Mod. Phys. D",
    volume = "30",
    number = "07",
    pages = "2130002",
    year = "2021"
}

@article{Jang:2022tsp,
    author = "Jang, Wooyoung and Kim, Doojin and Kong, Kyoungchul and Kwon, Youngjoon and Park, Jong-Chul and Ryu, Min Sang and Shin, Seodong and Van de Water, Richard G. and Yang, Un-Ki and Yu, Jaehoon",
    title = "{Search prospects for axionlike particles at rare nuclear isotope accelerator facilities}",
    eprint = "2207.02223",
    archivePrefix = "arXiv",
    primaryClass = "hep-ph",
    reportNumber = "MI-HET-782",
    doi = "10.1103/PhysRevD.107.L031901",
    journal = "Phys. Rev. D",
    volume = "107",
    number = "3",
    pages = "L031901",
    year = "2023"
}

@article{Dutta:2023abe,
    author = "Dutta, Bhaskar and Kim, Doojin and Kim, Hyunyong",
    title = "{Proposal to use LHC general-purpose detectors in {\textquotedblleft}beam-dump{\textquotedblright} measurements for long-lived particles}",
    eprint = "2305.16383",
    archivePrefix = "arXiv",
    primaryClass = "hep-ph",
    reportNumber = "MI-HET-805",
    doi = "10.1016/j.physletb.2025.139246",
    journal = "Phys. Lett. B",
    volume = "861",
    pages = "139246",
    year = "2025"
}

@book{Ahdida:2019ubf,
    author = "Ahdida, C. C. and others",
    editor = "Calviani, M. and Goddard, B. and Jacobsson, R. and Lamont, M.",
    title = "{SPS Beam Dump Facility - Comprehensive Design Study}",
    eprint = "1912.06356",
    archivePrefix = "arXiv",
    primaryClass = "physics.acc-ph",
    reportNumber = "CERN-PBC-REPORT-2019-005, CERN-2020-002",
    doi = "10.23731/CYRM-2020-002",
    publisher = "CERN",
    isbn = "978-92-9083-558-5, 978-92-9083-557-8",
    series = "CERN Yellow Reports: Monographs",
    volume = "2/2020",
    year = "2020"
}

@article{Alekhin:2015byh,
    author = "Alekhin, Sergey and others",
    title = "{A facility to Search for Hidden Particles at the CERN SPS: the SHiP physics case}",
    eprint = "1504.04855",
    archivePrefix = "arXiv",
    primaryClass = "hep-ph",
    reportNumber = "CERN-SPSC-2015-017, SPSC-P-350-ADD-1",
    doi = "10.1088/0034-4885/79/12/124201",
    journal = "Rept. Prog. Phys.",
    volume = "79",
    number = "12",
    pages = "124201",
    year = "2016"
}

@article{GEANT4:2002zbu,
    author = "Agostinelli, S. and others",
    collaboration = "GEANT4",
    title = "{GEANT4--a simulation toolkit}",
    reportNumber = "SLAC-PUB-9350, FERMILAB-PUB-03-339, CERN-IT-2002-003",
    doi = "10.1016/S0168-9002(03)01368-8",
    journal = "Nucl. Instrum. Meth. A",
    volume = "506",
    pages = "250--303",
    year = "2003"
}

@article{Maestre:2021ajm,
    author = "Maestre, J. and others",
    title = "{Design and behaviour of the Large Hadron Collider external beam dumps capable of receiving 539 MJ/dump}",
    eprint = "2110.08783",
    archivePrefix = "arXiv",
    primaryClass = "physics.acc-ph",
    doi = "10.1088/1748-0221/16/11/P11019",
    journal = "JINST",
    volume = "16",
    number = "11",
    pages = "P11019",
    year = "2021"
}

@article{Ainsworth:2021ahm,
    author = "Ainsworth, Robert and others",
    title = "{An Upgrade Path for the Fermilab Accelerator Complex}",
    eprint = "2106.02133",
    archivePrefix = "arXiv",
    primaryClass = "physics.acc-ph",
    reportNumber = "TM-2754-AD-APC-PIP2-TD, FERMILAB-TM-2754-AD-APC-PIP2-TD",
    month = "6",
    journal = "",
    year = "2021"
}

@article{Krasznahorkay:2019lyl,
    author = "Krasznahorkay, A. J. and others",
    title = "{New evidence supporting the existence of the hypothetic X17 particle}",
    eprint = "1910.10459",
    archivePrefix = "arXiv",
    primaryClass = "nucl-ex",
    month = "10",
    journal = "",
    year = "2019"
}

@article{Krasznahorkay:2021joi,
    author = "Krasznahorkay, A. J. and Csatl\'os, M. and Csige, L. and Guly\'as, J. and Krasznahorkay, A. and Nyak\'o, B. M. and Rajta, I. and Tim\'ar, J. and Vajda, I. and Sas, N. J.",
    title = "{New anomaly observed in He4 supports the existence of the hypothetical X17 particle}",
    eprint = "2104.10075",
    archivePrefix = "arXiv",
    primaryClass = "nucl-ex",
    doi = "10.1103/PhysRevC.104.044003",
    journal = "Phys. Rev. C",
    volume = "104",
    number = "4",
    pages = "044003",
    year = "2021"
}

@article{Krasznahorkay:2022pxs,
    author = "Krasznahorkay, A. J. and others",
    title = "{New anomaly observed in C12 supports the existence and the vector character of the hypothetical X17 boson}",
    eprint = "2209.10795",
    archivePrefix = "arXiv",
    primaryClass = "nucl-ex",
    doi = "10.1103/PhysRevC.106.L061601",
    journal = "Phys. Rev. C",
    volume = "106",
    number = "6",
    pages = "L061601",
    year = "2022"
}

@article{Krasznahorkay:2023sax,
    author = "Krasznahorkay, A. J. and Krasznahorkay, A. and Csatl\'os, M. and Csige, L. and Tim\'ar, J. and Begala, M. and Krak\'o, A. and Rajta, I. and Vajda, I.",
    title = "{Observation of the X17 anomaly in the decay of the Giant Dipole Resonance of $^8$Be}",
    eprint = "2308.06473",
    archivePrefix = "arXiv",
    primaryClass = "nucl-ex",
    month = "8",
    journal = "",
    year = "2023"
}

@article{Primakoff:1951iae,
    author = "Primakoff, H.",
    title = "{Photoproduction of neutral mesons in nuclear electric fields and the mean life of the neutral meson}",
    doi = "10.1103/PhysRev.81.899",
    journal = "Phys. Rev.",
    volume = "81",
    pages = "899",
    year = "1951"
}

@article{Dent:2019ueq,
    author = "Dent, James B. and Dutta, Bhaskar and Kim, Doojin and Liao, Shu and Mahapatra, Rupak and Sinha, Kuver and Thompson, Adrian",
    title = "{New Directions for Axion Searches via Scattering at Reactor Neutrino Experiments}",
    eprint = "1912.05733",
    archivePrefix = "arXiv",
    primaryClass = "hep-ph",
    doi = "10.1103/PhysRevLett.124.211804",
    journal = "Phys. Rev. Lett.",
    volume = "124",
    number = "21",
    pages = "211804",
    year = "2020"
}

@article{Okun:1982xi,
    author = "Okun, L. B.",
    title = "{LIMITS OF ELECTRODYNAMICS: PARAPHOTONS?}",
    reportNumber = "ITEP-48-1982",
    journal = "Sov. Phys. JETP",
    volume = "56",
    pages = "502",
    year = "1982"
}

@article{Galison:1983pa,
    author = "Galison, Peter and Manohar, Aneesh",
    title = "{TWO Z's OR NOT TWO Z's?}",
    reportNumber = "HUTP-83/A059",
    doi = "10.1016/0370-2693(84)91161-4",
    journal = "Phys. Lett. B",
    volume = "136",
    pages = "279--283",
    year = "1984"
}

@article{Holdom:1985ag,
    author = "Holdom, Bob",
    title = "{Two U(1)'s and Epsilon Charge Shifts}",
    reportNumber = "UTPT-85-30",
    doi = "10.1016/0370-2693(86)91377-8",
    journal = "Phys. Lett. B",
    volume = "166",
    pages = "196--198",
    year = "1986"
}

@article{Chun:2010ve,
    author = "Chun, Eung Jin and Park, Jong-Chul and Scopel, Stefano",
    title = "{Dark matter and a new gauge boson through kinetic mixing}",
    eprint = "1011.3300",
    archivePrefix = "arXiv",
    primaryClass = "hep-ph",
    reportNumber = "KIAS-P010015",
    doi = "10.1007/JHEP02(2011)100",
    journal = "JHEP",
    volume = "02",
    pages = "100",
    year = "2011"
}

@article{ParticleDataGroup:2024cfk,
    author = "Navas, S. and others",
    collaboration = "Particle Data Group",
    title = "{Review of particle physics}",
    doi = "10.1103/PhysRevD.110.030001",
    journal = "Phys. Rev. D",
    volume = "110",
    number = "3",
    pages = "030001",
    year = "2024"
}

@article{Georgi:1981pu,
    author = "Georgi, Howard M. and Hall, Lawrence J. and Wise, Mark B.",
    title = "{Grand Unified Models With an Automatic {Peccei-Quinn} Symmetry}",
    reportNumber = "HUTP-81/A031",
    doi = "10.1016/0550-3213(81)90433-8",
    journal = "Nucl. Phys. B",
    volume = "192",
    pages = "409--416",
    year = "1981"
}

@article{Choi:2009jt,
    author = "Choi, Kang-Sin and Nilles, Hans Peter and Ramos-Sanchez, Saul and Vaudrevange, Patrick K. S.",
    title = "{Accions}",
    eprint = "0902.3070",
    archivePrefix = "arXiv",
    primaryClass = "hep-th",
    reportNumber = "DESY-09-021, KUNS-2190, LMU-ASC-08-09",
    doi = "10.1016/j.physletb.2009.04.028",
    journal = "Phys. Lett. B",
    volume = "675",
    pages = "381--386",
    year = "2009"
}

@article{Dias:2014osa,
    author = "Dias, A. G. and Machado, A. C. B. and Nishi, C. C. and Ringwald, A. and Vaudrevange, P.",
    title = "{The Quest for an Intermediate-Scale Accidental Axion and Further ALPs}",
    eprint = "1403.5760",
    archivePrefix = "arXiv",
    primaryClass = "hep-ph",
    reportNumber = "DESY-14-020",
    doi = "10.1007/JHEP06(2014)037",
    journal = "JHEP",
    volume = "06",
    pages = "037",
    year = "2014"
}

@article{Kim:2024vxg,
    author = "Kim, Doojin and Yu, Jaehoon and Park, Jong-Chul and Kim, Hyunyong",
    title = "{Beam-dump ceiling and its experimental implications: The case of a portable experiment}",
    eprint = "2401.09529",
    archivePrefix = "arXiv",
    primaryClass = "hep-ph",
    reportNumber = "MI-HET-824",
    doi = "10.1103/5nst-v9lh",
    journal = "Phys. Rev. D",
    volume = "113",
    number = "11",
    pages = "115006",
    year = "2026"
}

@article{Peccei:1977hh,
    author = "Peccei, R. D. and Quinn, Helen R.",
    title = "{CP Conservation in the Presence of Instantons}",
    reportNumber = "ITP-568-STANFORD",
    doi = "10.1103/PhysRevLett.38.1440",
    journal = "Phys. Rev. Lett.",
    volume = "38",
    pages = "1440--1443",
    year = "1977"
}

@article{Wilczek:1977pj,
    author = "Wilczek, Frank",
    title = "{Problem of Strong  $P$  and  $T$  Invariance in the Presence of Instantons}",
    reportNumber = "Print-77-0939 (COLUMBIA)",
    doi = "10.1103/PhysRevLett.40.279",
    journal = "Phys. Rev. Lett.",
    volume = "40",
    pages = "279--282",
    year = "1978"
}

@article{Weinberg:1977ma,
    author = "Weinberg, Steven",
    title = "{A New Light Boson?}",
    reportNumber = "HUTP-77/A074",
    doi = "10.1103/PhysRevLett.40.223",
    journal = "Phys. Rev. Lett.",
    volume = "40",
    pages = "223--226",
    year = "1978"
}

@article{Kim:1979if,
    author = "Kim, Jihn E.",
    title = "{Weak Interaction Singlet and Strong CP Invariance}",
    reportNumber = "UPR-0120T",
    doi = "10.1103/PhysRevLett.43.103",
    journal = "Phys. Rev. Lett.",
    volume = "43",
    pages = "103",
    year = "1979"
}

@article{Jaeckel:2010ni,
    author = "Jaeckel, Joerg and Ringwald, Andreas",
    title = "{The Low-Energy Frontier of Particle Physics}",
    eprint = "1002.0329",
    archivePrefix = "arXiv",
    primaryClass = "hep-ph",
    reportNumber = "CPT-10-18, DESY-10-016, IPPP-10-09",
    doi = "10.1146/annurev.nucl.012809.104433",
    journal = "Ann. Rev. Nucl. Part. Sci.",
    volume = "60",
    pages = "405--437",
    year = "2010"
}

@article{DiLuzio:2020wdo,
    author = "Di Luzio, Luca and Giannotti, Maurizio and Nardi, Enrico and Visinelli, Luca",
    title = "{The landscape of QCD axion models}",
    eprint = "2003.01100",
    archivePrefix = "arXiv",
    primaryClass = "hep-ph",
    reportNumber = "DESY 20-036, DESY-20-036",
    doi = "10.1016/j.physrep.2020.06.002",
    journal = "Phys. Rept.",
    volume = "870",
    pages = "1--117",
    year = "2020"
}

@article{Alonso-Alvarez:2018irt,
    author = "Alonso-\'Alvarez, G. and Gavela, M. B. and Quilez, P.",
    title = "{Axion couplings to electroweak gauge bosons}",
    eprint = "1811.05466",
    archivePrefix = "arXiv",
    primaryClass = "hep-ph",
    reportNumber = "IFT-UAM/CSIC-18-110, FTUAM-18-25",
    doi = "10.1140/epjc/s10052-019-6732-5",
    journal = "Eur. Phys. J. C",
    volume = "79",
    number = "3",
    pages = "223",
    year = "2019"
}

@article{Hook:2019qoh,
    author = "Hook, Anson and Kumar, Soubhik and Liu, Zhen and Sundrum, Raman",
    title = "{High Quality QCD Axion and the LHC}",
    eprint = "1911.12364",
    archivePrefix = "arXiv",
    primaryClass = "hep-ph",
    reportNumber = "UMD-PP-019-07",
    doi = "10.1103/PhysRevLett.124.221801",
    journal = "Phys. Rev. Lett.",
    volume = "124",
    number = "22",
    pages = "221801",
    year = "2020"
}

@article{Zioutas:1998cc,
    author = "Zioutas, K. and others",
    title = "{A Decommissioned LHC model magnet as an axion telescope}",
    eprint = "astro-ph/9801176",
    archivePrefix = "arXiv",
    doi = "10.1016/S0168-9002(98)01442-9",
    journal = "Nucl. Instrum. Meth. A",
    volume = "425",
    pages = "480--489",
    year = "1999"
}

@article{CAST:2017uph,
    author = "Anastassopoulos, V. and others",
    collaboration = "CAST",
    title = "{New CAST Limit on the Axion-Photon Interaction}",
    eprint = "1705.02290",
    archivePrefix = "arXiv",
    primaryClass = "hep-ex",
    doi = "10.1038/nphys4109",
    journal = "Nature Phys.",
    volume = "13",
    pages = "584--590",
    year = "2017"
}

@article{Kahn:2016aff,
    author = "Kahn, Yonatan and Safdi, Benjamin R. and Thaler, Jesse",
    title = "{Broadband and Resonant Approaches to Axion Dark Matter Detection}",
    eprint = "1602.01086",
    archivePrefix = "arXiv",
    primaryClass = "hep-ph",
    reportNumber = "MIT-CTP-4763, PUPT-2497",
    doi = "10.1103/PhysRevLett.117.141801",
    journal = "Phys. Rev. Lett.",
    volume = "117",
    number = "14",
    pages = "141801",
    year = "2016"
}

@inproceedings{Salemi:2019xgl,
    author = "Salemi, Chiara P.",
    collaboration = "ABRACADABRA",
    title = "{First Results from ABRACADABRA-10cm: A Search for Low-Mass Axion Dark Matter}",
    booktitle = "{54th Rencontres de Moriond on Electroweak Interactions and Unified Theories}",
    eprint = "1905.06882",
    archivePrefix = "arXiv",
    primaryClass = "hep-ex",
    pages = "229--234",
    year = "2019"
}

@article{ADMX:2001dbg,
    author = "Asztalos, Stephen J. and others",
    collaboration = "ADMX",
    title = "{Large scale microwave cavity search for dark matter axions}",
    doi = "10.1103/PhysRevD.64.092003",
    journal = "Phys. Rev. D",
    volume = "64",
    pages = "092003",
    year = "2001"
}

@article{ADMX:2018gho,
    author = "Du, N. and others",
    collaboration = "ADMX",
    title = "{A Search for Invisible Axion Dark Matter with the Axion Dark Matter Experiment}",
    eprint = "1804.05750",
    archivePrefix = "arXiv",
    primaryClass = "hep-ex",
    reportNumber = "FERMILAB-PUB-18-101-AD-AE",
    doi = "10.1103/PhysRevLett.120.151301",
    journal = "Phys. Rev. Lett.",
    volume = "120",
    number = "15",
    pages = "151301",
    year = "2018"
}

@article{JacksonKimball:2017elr,
    author = "Jackson Kimball, Derek F. and others",
    editor = "Carosi, Gianpaolo and Rybka, Gray",
    title = "{Overview of the Cosmic Axion Spin Precession Experiment (CASPEr)}",
    eprint = "1711.08999",
    archivePrefix = "arXiv",
    primaryClass = "physics.ins-det",
    doi = "10.1007/978-3-030-43761-9_13",
    journal = "Springer Proc. Phys.",
    volume = "245",
    pages = "105--121",
    year = "2020"
}

@article{Brubaker:2016ktl,
    author = "Brubaker, B. M. and others",
    title = "{First results from a microwave cavity axion search at 24 $\mu$eV}",
    eprint = "1610.02580",
    archivePrefix = "arXiv",
    primaryClass = "astro-ph.CO",
    doi = "10.1103/PhysRevLett.118.061302",
    journal = "Phys. Rev. Lett.",
    volume = "118",
    number = "6",
    pages = "061302",
    year = "2017"
}

@inproceedings{Droster:2019fur,
    author = "Droster, Alex and van Bibber, Karl",
    collaboration = "HAYSTAC",
    title = "{HAYSTAC Status, Results, and Plans}",
    booktitle = "{13th Conference on the Intersections of Particle and Nuclear Physics}",
    eprint = "1901.01668",
    archivePrefix = "arXiv",
    primaryClass = "physics.ins-det",
    reportNumber = "CIPANP2018-vanBibber",
    month = "1",
    year = "2019"
}

@inproceedings{Spector:2019ooq,
    author = "Spector, Aaron",
    collaboration = "ALPS",
    title = "{ALPSII Status Report}",
    booktitle = "{14th Patras Workshop on Axions, WIMPs and WISPs}",
    eprint = "1906.09011",
    archivePrefix = "arXiv",
    primaryClass = "physics.ins-det",
    month = "6",
    year = "2019"
}

@article{Melissinos:2008vn,
    author = "Melissinos, Adrian C.",
    title = "{Search for Cosmic Axions using an Optical Interferometer}",
    eprint = "0807.1092",
    archivePrefix = "arXiv",
    primaryClass = "hep-ph",
    doi = "10.1103/PhysRevLett.102.202001",
    journal = "Phys. Rev. Lett.",
    volume = "102",
    pages = "202001",
    year = "2009"
}

@article{DeRocco:2018jwe,
    author = "DeRocco, William and Hook, Anson",
    title = "{Axion interferometry}",
    eprint = "1802.07273",
    archivePrefix = "arXiv",
    primaryClass = "hep-ph",
    doi = "10.1103/PhysRevD.98.035021",
    journal = "Phys. Rev. D",
    volume = "98",
    number = "3",
    pages = "035021",
    year = "2018"
}

@article{Liu:2018icu,
    author = "Liu, Hongwan and Elwood, Brodi D. and Evans, Matthew and Thaler, Jesse",
    title = "{Searching for Axion Dark Matter with Birefringent Cavities}",
    eprint = "1809.01656",
    archivePrefix = "arXiv",
    primaryClass = "hep-ph",
    reportNumber = "MIT-CTP/5048",
    doi = "10.1103/PhysRevD.100.023548",
    journal = "Phys. Rev. D",
    volume = "100",
    number = "2",
    pages = "023548",
    year = "2019"
}

@article{Obata:2018vvr,
    author = "Obata, Ippei and Fujita, Tomohiro and Michimura, Yuta",
    title = "{Optical Ring Cavity Search for Axion Dark Matter}",
    eprint = "1805.11753",
    archivePrefix = "arXiv",
    primaryClass = "astro-ph.CO",
    doi = "10.1103/PhysRevLett.121.161301",
    journal = "Phys. Rev. Lett.",
    volume = "121",
    number = "16",
    pages = "161301",
    year = "2018"
}

@article{Feng:2018pew,
    author = "Feng, Jonathan L. and Galon, Iftah and Kling, Felix and Trojanowski, Sebastian",
    title = "{Axionlike particles at FASER: The LHC as a photon beam dump}",
    eprint = "1806.02348",
    archivePrefix = "arXiv",
    primaryClass = "hep-ph",
    reportNumber = "UCI-TR-2018-02",
    doi = "10.1103/PhysRevD.98.055021",
    journal = "Phys. Rev. D",
    volume = "98",
    number = "5",
    pages = "055021",
    year = "2018"
}

@article{Berlin:2018bsc,
    author = "Berlin, Asher and Blinov, Nikita and Krnjaic, Gordan and Schuster, Philip and Toro, Natalia",
    title = "{Dark Matter, Millicharges, Axion and Scalar Particles, Gauge Bosons, and Other New Physics with LDMX}",
    eprint = "1807.01730",
    archivePrefix = "arXiv",
    primaryClass = "hep-ph",
    reportNumber = "FERMILAB-PUB-18-310-A, SLAC-PUB-17297",
    doi = "10.1103/PhysRevD.99.075001",
    journal = "Phys. Rev. D",
    volume = "99",
    number = "7",
    pages = "075001",
    year = "2019"
}

@article{LDMX:2018cma,
    author = "\r{A}kesson, Torsten and others",
    collaboration = "LDMX",
    title = "{Light Dark Matter eXperiment (LDMX)}",
    eprint = "1808.05219",
    archivePrefix = "arXiv",
    primaryClass = "hep-ex",
    reportNumber = "FERMILAB-PUB-18-324-A, SLAC-PUB-17303",
    month = "8",
    journal = "",
    year = "2018"
}

@inproceedings{Volpe:2019nzt,
    author = "Volpe, Roberta",
    title = "{Search for exotic decays at NA62}",
    booktitle = "{Meeting of the Division of Particles and Fields of the American Physical Society}",
    eprint = "1910.10429",
    archivePrefix = "arXiv",
    primaryClass = "hep-ex",
    month = "10",
    year = "2019"
}

@article{Berlin:2018pwi,
    author = "Berlin, Asher and Gori, Stefania and Schuster, Philip and Toro, Natalia",
    title = "{Dark Sectors at the Fermilab SeaQuest Experiment}",
    eprint = "1804.00661",
    archivePrefix = "arXiv",
    primaryClass = "hep-ph",
    reportNumber = "SLAC-PUB-17238",
    doi = "10.1103/PhysRevD.98.035011",
    journal = "Phys. Rev. D",
    volume = "98",
    number = "3",
    pages = "035011",
    year = "2018"
}

@article{Bauer:2018uxu,
    author = "Bauer, Martin and Heiles, Mathias and Neubert, Matthias and Thamm, Andrea",
    title = "{Axion-Like Particles at Future Colliders}",
    eprint = "1808.10323",
    archivePrefix = "arXiv",
    primaryClass = "hep-ph",
    reportNumber = "CERN-TH-2018-199, MITP/18-075",
    doi = "10.1140/epjc/s10052-019-6587-9",
    journal = "Eur. Phys. J. C",
    volume = "79",
    number = "1",
    pages = "74",
    year = "2019"
}

@article{NOMAD:2000usb,
    author = "Astier, P. and others",
    collaboration = "NOMAD",
    title = "{Search for eV (pseudo)scalar penetrating particles in the SPS neutrino beam}",
    reportNumber = "CERN-EP-2000-042",
    doi = "10.1016/S0370-2693(00)00375-0",
    journal = "Phys. Lett. B",
    volume = "479",
    pages = "371--380",
    year = "2000"
}

@article{Bonivento:2019sri,
    author = "Bonivento, Walter M. and Kim, Doojin and Sinha, Kuver",
    title = "{PASSAT: Particle Accelerator helioScopes for Slim Axion-like-particle deTection}",
    eprint = "1909.03071",
    archivePrefix = "arXiv",
    primaryClass = "hep-ph",
    reportNumber = "MI-TH-1934",
    doi = "10.1140/epjc/s10052-020-7719-y",
    journal = "Eur. Phys. J. C",
    volume = "80",
    number = "2",
    pages = "164",
    year = "2020"
}

@article{Abe:2012ut,
    author = "Abe, K. and others",
    title = "{Search for solar axions in XMASS, a large liquid-xenon detector}",
    eprint = "1212.6153",
    archivePrefix = "arXiv",
    primaryClass = "astro-ph.CO",
    doi = "10.1016/j.physletb.2013.05.060",
    journal = "Phys. Lett. B",
    volume = "724",
    pages = "46--50",
    year = "2013"
}

@article{EDELWEISS:2018tde,
    author = "Armengaud, E. and others",
    collaboration = "EDELWEISS",
    title = "{Searches for electron interactions induced by new physics in the EDELWEISS-III Germanium bolometers}",
    eprint = "1808.02340",
    archivePrefix = "arXiv",
    primaryClass = "hep-ex",
    doi = "10.1103/PhysRevD.98.082004",
    journal = "Phys. Rev. D",
    volume = "98",
    number = "8",
    pages = "082004",
    year = "2018"
}

@article{LUX:2017glr,
    author = "Akerib, D. S. and others",
    collaboration = "LUX",
    title = "{First Searches for Axions and Axionlike Particles with the LUX Experiment}",
    eprint = "1704.02297",
    archivePrefix = "arXiv",
    primaryClass = "astro-ph.CO",
    doi = "10.1103/PhysRevLett.118.261301",
    journal = "Phys. Rev. Lett.",
    volume = "118",
    number = "26",
    pages = "261301",
    year = "2017"
}

@article{PandaX:2017ock,
    author = "Fu, Changbo and others",
    collaboration = "PandaX",
    title = "{Limits on Axion Couplings from the First 80 Days of Data of the PandaX-II Experiment}",
    eprint = "1707.07921",
    archivePrefix = "arXiv",
    primaryClass = "hep-ex",
    doi = "10.1103/PhysRevLett.119.181806",
    journal = "Phys. Rev. Lett.",
    volume = "119",
    number = "18",
    pages = "181806",
    year = "2017"
}

@article{XENON:2019gfn,
    author = "Aprile, E. and others",
    collaboration = "XENON",
    title = "{Light Dark Matter Search with Ionization Signals in XENON1T}",
    eprint = "1907.11485",
    archivePrefix = "arXiv",
    primaryClass = "hep-ex",
    doi = "10.1103/PhysRevLett.123.251801",
    journal = "Phys. Rev. Lett.",
    volume = "123",
    number = "25",
    pages = "251801",
    year = "2019"
}

@article{SuperCDMS:2019jxx,
    author = "Aralis, T. and others",
    collaboration = "SuperCDMS",
    title = "{Constraints on dark photons and axionlike particles from the SuperCDMS Soudan experiment}",
    eprint = "1911.11905",
    archivePrefix = "arXiv",
    primaryClass = "hep-ex",
    reportNumber = "FERMILAB-PUB-19-666-AE-TD",
    doi = "10.1103/PhysRevD.101.052008",
    journal = "Phys. Rev. D",
    volume = "101",
    number = "5",
    pages = "052008",
    year = "2020",
    note = "[Erratum: Phys.Rev.D 103, 039901 (2021)]"
}

@article{Davoudiasl:2009fe,
    author = "Davoudiasl, Hooman and Huber, Patrick",
    title = "{Thermal production of axions in the Earth}",
    eprint = "0903.0618",
    archivePrefix = "arXiv",
    primaryClass = "hep-ph",
    doi = "10.1103/PhysRevD.79.095024",
    journal = "Phys. Rev. D",
    volume = "79",
    pages = "095024",
    year = "2009"
}

@article{Bernabei:2001ny,
    author = "Bernabei, R. and others",
    title = "{Search for solar axions by Primakoff effect in NaI crystals}",
    doi = "10.1016/S0370-2693(01)00840-1",
    journal = "Phys. Lett. B",
    volume = "515",
    pages = "6--12",
    year = "2001"
}

@article{Armengaud:2013rta,
    author = "Armengaud, E. and others",
    title = "{Axion searches with the EDELWEISS-II experiment}",
    eprint = "1307.1488",
    archivePrefix = "arXiv",
    primaryClass = "astro-ph.CO",
    doi = "10.1088/1475-7516/2013/11/067",
    journal = "JCAP",
    volume = "11",
    pages = "067",
    year = "2013"
}

@article{XMASS:2017sij,
    author = "Oka, N. and others",
    collaboration = "XMASS",
    title = "{Search for solar Kaluza\textendash{}Klein axions by annual modulation with the XMASS-I detector}",
    eprint = "1707.08995",
    archivePrefix = "arXiv",
    primaryClass = "hep-ex",
    doi = "10.1093/ptep/ptx137",
    journal = "PTEP",
    volume = "2017",
    number = "10",
    pages = "103C01",
    year = "2017"
}

@article{Jho:2022wxd,
    author = "Jho, Yongsoo and Kim, Tae-Geun and Park, Jong-Chul and Park, Seong Chan and Park, Yeji",
    title = "{Primordial Black Holes as a Factory of Axions: Extragalactic Photons from Axions}",
    eprint = "2212.11977",
    archivePrefix = "arXiv",
    primaryClass = "hep-ph",
    doi = "10.1093/ptep/ptag011",
    journal = "PTEP",
    volume = "2026",
    number = "2",
    pages = "023B07",
    year = "2026"
}

@article{Lewin:1995rx,
    author = "Lewin, J.D. and Smith, P.F.",
    title = "{Review of mathematics, numerical factors, and corrections for dark matter experiments based on elastic nuclear recoil}",
    reportNumber = "RAL-TR-95-024",
    doi = "10.1016/S0927-6505(96)00047-3",
    journal = "Astropart. Phys.",
    volume = "6",
    pages = "87--112",
    year = "1996"
}

@misc{xcom,
  author = {Berger, M.J. and Hubbell, J.H. and Seltzer, S.M. and Chang, J. and Coursey, J.S. and Sukumar, R. and Zucker, D.S. and Olsen, K.},
  title = {{XCOM}: Photon Cross Section Database (version 1.5)},
  howpublished = {\url{http://physics.nist.gov/xcom}},
  year = 2010
}

@article{DIDDENS198027,
title = {A detector for neutral-current interactions of high-energy neutrinos},
journal = {Nuclear Instruments and Methods},
volume = {178},
number = {1},
pages = {27-48},
year = {1980},
issn = {0029-554X},
doi = {https://doi.org/10.1016/0029-554X(80)90854-X},
url = {https://www.sciencedirect.com/science/article/pii/0029554X8090854X},
author = {A.N. Diddens and others}
}

@techreport{Abashian:1980pb,
    institution = "SLAC",
    author = "Abashian, A. and Bjorken, J. D. and Mo, Luke W. and Nelson, W. Ralph and Tsai, Yung-Su",
    title = "{Proposal to Search for Low Mass, Metastable, Neutral Particles at {SLAC}}",
    reportNumber = "SLAC-PROPOSAL-E-137",
    month = "7",
    year = "1980"
}

@techreport{Arnold:1986az,
    institution = "SLAC",
    author = "Arnold, R. G. and others",
    title = "{A PROPOSAL TO SEARCH FOR SHORTLIVED NEUTRAL BOSONS IN A BEAM DUMP EXPERIMENT}",
    reportNumber = "SLAC-PROPOSAL-E-141",
    month = "3",
    year = "1986"
}

@article{Chrien:1987rq,
    author = "Chrien, R. E. and Hungerford, E. V. and Kishimoto, T.",
    title = "{Continuum Effects and the Interpretation of $\Sigma$ Hypernuclei}",
    doi = "10.1103/PhysRevC.35.1589",
    journal = "Phys. Rev. C",
    volume = "35",
    pages = "1589--1591",
    year = "1987"
}

@article{LSND:1996jxj,
    author = "Athanassopoulos, C and others",
    collaboration = "LSND",
    title = "{The Liquid scintillator neutrino detector and LAMPF neutrino source}",
    eprint = "nucl-ex/9605002",
    archivePrefix = "arXiv",
    doi = "10.1016/S0168-9002(96)01155-2",
    journal = "Nucl. Instrum. Meth. A",
    volume = "388",
    pages = "149--172",
    year = "1997"
}

@article{Andreas:2013lya,
    author = "Andreas, S. and others",
    title = "{Proposal for an Experiment to Search for Light Dark Matter at the SPS}",
    eprint = "1312.3309",
    archivePrefix = "arXiv",
    primaryClass = "hep-ex",
    month = "12",
    journal = "",
    year = "2013"
}

@article{Davier:1989wz,
    author = "Davier, M. and Nguyen Ngoc, H.",
    title = "{An Unambiguous Search for a Light Higgs Boson}",
    reportNumber = "LAL 89-24",
    doi = "10.1016/0370-2693(89)90174-3",
    journal = "Phys. Lett. B",
    volume = "229",
    pages = "150--155",
    year = "1989"
}

@proceedings{Sissakian:2005tgz,
    editor = "Sissakian, A. N. and Burov, V. V. and Malakhov, A. I.",
    title = "{Proceedings, 17th International Baldin Seminar on High Energy Physics Problems, Relativistic Nuclear Physics and Quantum Chromodynamics (ISHEPP 2004), Vol.1}: {Dubna, Russia, September 27-October 2, 2004}",
    publisher = "Joint Institute for Nuclear Research",
    address = "Dubna",
    year = "2005"
}

@article{NOMAD:1997pcg,
    author = "Altegoer, J. and others",
    collaboration = "NOMAD",
    title = "{The NOMAD experiment at the CERN SPS}",
    reportNumber = "CERN-PPE-97-059, CERN-PPE-97-59",
    doi = "10.1016/S0168-9002(97)01079-6",
    journal = "Nucl. Instrum. Meth. A",
    volume = "404",
    pages = "96--128",
    year = "1998"
}

@article{Blumlein:1990ay,
    author = "Blumlein, J. and others",
    title = "{Limits on neutral light scalar and pseudoscalar particles in a proton beam dump experiment}",
    reportNumber = "PHE-90-03",
    doi = "10.1007/BF01548556",
    journal = "Z. Phys. C",
    volume = "51",
    pages = "341--350",
    year = "1991"
}

@article{Markiewicz:2022pgr,
    author = "Markiewicz, Tom and Raubenheimer, Tor and Toro, Natalia",
    title = "{The SLAC Linac to ESA (LESA) Beamline for Dark Sector Searches and Test Beams}",
    eprint = "2205.13215",
    archivePrefix = "arXiv",
    primaryClass = "physics.acc-ph",
    month = "5",
    journal = "",
    year = "2022"
}

@article{DAMSA:2026wp,
    author = "Bhattarai, Prithak and Brandt, Andrew and Bross, Alan and others",
    collaboration = "DAMSA",
    title = "{DAMSA Experiment Conceptual Design White Paper}",
    eprint = "2601.15255",
    archivePrefix = "arXiv",
    primaryClass = "hep-ex",
    month = "1",
    journal = "",
    year = "2026"
}

@article{Bhattarai:2026wxm,
    author = "Bhattarai, Prithak and others",
    title = "{The DAMSA Experiment}",
    eprint = "2604.28133",
    archivePrefix = "arXiv",
    primaryClass = "hep-ex",
    reportNumber = "NIMA-D-26-00502, FERMILAB-PUB-26-0311-PPD",
    month = "4",
    journal = "",
    year = "2026"
}

@article{Yu:2025mlx,
    author = "Yu, Jaehoon and Kim, Doojin and Yang, Un-Ki",
    collaboration = "DAMSA",
    title = "{The DArk Messenger Searches at an Accelerator Experiment, A Case of a Table-Top Scale Experiment at a Beam Dump}",
    eprint = "2504.02923",
    archivePrefix = "arXiv",
    primaryClass = "hep-ex",
    reportNumber = "FERMILAB-PUB-24-0873",
    month = "4",
    journal = "",
    year = "2025"
}

@article{Payez:2014xsa,
    author = "Payez, Alexandre and Evoli, Carmelo and Fischer, Tobias and Giannotti, Maurizio and Mirizzi, Alessandro and Ringwald, Andreas",
    title = "{Revisiting the SN1987A gamma-ray limit on ultralight axion-like particles}",
    eprint = "1410.3747",
    archivePrefix = "arXiv",
    primaryClass = "astro-ph.HE",
    reportNumber = "DESY-14-164",
    doi = "10.1088/1475-7516/2015/02/006",
    journal = "JCAP",
    volume = "02",
    pages = "006",
    year = "2015"
}

\end{document}